\documentclass[prl,twocolumn,nofootinbib,aps,preprintnumbers,superscriptaddress,floatfix,showkeys, 10pt]{revtex4-2}
\usepackage[english]{babel}
\usepackage{graphicx}
\usepackage{dcolumn}
\usepackage{stackengine}
\usepackage{bm}
\usepackage{wrapfig}
\usepackage{mdframed} 
\usepackage{amsmath}
\usepackage{amssymb}

\usepackage{braket}
\usepackage{booktabs}
\usepackage{array}
\usepackage[table]{xcolor} 
\usepackage{multirow} 
\usepackage{colortbl} 
\usepackage{siunitx}  

\definecolor{headerblue}{RGB}{50, 90, 140}
\definecolor{rowblue}{RGB}{225, 235, 245}
\definecolor{rowgreen}{RGB}{235, 245, 235}
\definecolor{rowyellow}{RGB}{255, 245, 225}
\usepackage[colorinlistoftodos, color=green!40, prependcaption]{todonotes}
\usepackage[utf8]{inputenc}

\usepackage[hidelinks]{hyperref}
\hypersetup{
     colorlinks=true,
    linkcolor=cyan,
    urlcolor=black,
    citecolor=blue
}

\usepackage{cleveref}
\newcommand{\Bich}{\mathrm{Bi_2O_2Ch}}
\newcommand{\Bis}{\mathrm{Bi_2O_2S}}
\newcommand{\Bise}{\mathrm{Bi_2O_2Se}}
\newcommand{\Bite}{\mathrm{Bi_2O_2Te}}

\newcommand{\EG}{E_\Gamma}
\newcommand{\EM}{E_M}
\newcommand{\EX}{E_X}

\newcommand{\dz}{\delta e_z}
\newcommand{\dy}{\delta e_y}

\begin{document}
\setcounter{secnumdepth}{0}

\title{Distilling Microscopic Interactions into Analytical Descriptors for Band-Edge Prediction in Layered Oxychalcogenides}

\author{Subrata Pal}
\affiliation{Ann and H.J. Smead Aerospace Engineering Sciences, University of Colorado Boulder, Boulder, CO 80303, USA}
\affiliation{Department of Chemistry, University of Colorado Boulder, Boulder, CO 80309, USA}

\author{Sanghamitra Neogi}
\email{sanghamitra.neogi@colorado.edu}
\affiliation{Ann and H.J. Smead Aerospace Engineering Sciences, University of Colorado Boulder, Boulder, CO 80303, USA}

\date{\today} 

\begin{abstract}
Electronic band structures emerge from coupled orbital, bonding, structural, and spin--orbit effects, making it difficult to identify what drives changes in the band edges. We develop a theoretical framework that distills these interactions into analytical expressions for the conduction-band minimum (CBM) and valence-band maximum (VBM) of layered Bi$_2$O$_2$Ch (Ch = S, Se, Te). Starting from a spinor Slater--Koster tight-binding Hamiltonian fitted to mBJ+SOC calculations, we derive reduced orbital-channel energies that incorporate oxygen-mediated orbital-energy shifts and momentum-dependent Bi--Ch hopping. The CBM expression combines axial p$_z$-channel energies at $\Gamma$ and $M$, while the VBM expression uses an in-plane channel energy at $X$ and the average effective in-plane Bi and Ch orbital energy. These expressions capture the effects of hopping along tilted and axial Bi--Ch bonds and are calibrated for each compound. Evaluation on configurations excluded from calibration yields band-gap mean absolute errors of 38 meV for biaxial and 20 meV for $c$-axis strain. The calibrated model reproduces the near-gap-closing behavior of $\Bite$ within 8 meV in a strain configuration included in calibration. The framework identifies influential orbital interactions and provides a basis for band-gap engineering without repeated first-principles calculations after calibration.
\end{abstract}


\maketitle

Electronic band structures underpin the electrical, optical, and transport properties of materials, governing quantatities such as band gaps, carrier effective masses, optical transitions, and the availability of electronic states for charge transport. The ability to predict and control these properties is central to the development of materials for electronics, optoelectronics, energy conversion, and emerging quantum technologies. Advances in first-principles electronic-structure calculations and computational materials databases have substantially expanded our ability to evaluate electronic properties across diverse material systems~\cite{Jain2013,Butler2018}. Nevertheless, electronic band structures emerge from a complex interplay of atomic composition, orbital energies, chemical bonding, crystal symmetry, spin--orbit coupling (SOC), and structural geometry. These contributions are strongly coupled: modifying an atomic species, a bond length, or a lattice parameter can simultaneously alter orbital-energy alignment, hybridization, and electronic-state character. Consequently, even when the resulting band structure can be calculated accurately, identifying which microscopic interactions govern a particular band edge or its response to structural perturbations remains challenging.

Predicting an electronic property and explaining its microscopic origin are related but distinct challenges. First-principles methods provide detailed band energies, wavefunctions, orbital projections, and charge distributions, while data-driven approaches offer increasingly efficient means of predicting material properties~\cite{Jain2013,Butler2018}. Yet neither approach necessarily identifies which orbital interactions control a band edge or how their contributions evolve under strain. Orbital-resolved and bonding analyses offer valuable physical insight, but establishing compact quantitative relationships between microscopic interactions and band-edge energies remains difficult. A promising direction is therefore to distill a complex electronic structure into a small number of physically meaningful quantities that capture the essential roles of orbital-energy alignment, chemical bonding, SOC, and structural geometry. Such a representation could bridge detailed electronic-structure calculations and interpretable property prediction, allowing the mechanisms underlying electronic-property changes to be examined rather than relying solely on correlations between structural parameters and computed band gaps.

Layered bismuth oxychalcogenides, Bi$_2$O$_2$Ch (Ch = S, Se, Te), provide a particularly useful materials family for investigating this challenge. Their structures comprise positively charged [Bi$_2$O$_2$]$^{2+}$ slabs separated by chalcogenide layers, producing distinct intralayer and interlayer bonding environments~\cite{Wei2019,Song2019}. The interlayer interactions have a substantial electrostatic component, and the combination of structural anisotropy, Bi-derived relativistic effects, and orbital-dependent bonding gives rise to composition-sensitive electronic properties. Across the S--Se--Te series, the band gap generally decreases with increasing chalcogen atomic number, although its magnitude depends on crystal structure, experimental conditions, and the electronic-structure method~\cite{Bi2o2s,LUU2015219,Liu2024b,doi:10.1021/acs.nanolett.7b03020}. The electronic states near the band edges involve Bi- and chalcogen-derived p orbitals, with additional contributions from oxygen-mediated hybridization and SOC. These interconnected interactions make Bi$_2$O$_2$Ch particularly suitable for examining how chemical composition and local bonding determine electronic band-edge behavior.

The electronic properties of bismuth oxychalcogenides have been investigated extensively through experimental characterization and first-principles calculations. Angle-resolved photoemission spectroscopy and scanning tunnelling measurements have provided insight into the electronic structure of Bi$_2$O$_2$Se, while transport studies have demonstrated high carrier mobilities and their dependence on temperature, material quality, and dimensionality~\cite{Chen2018,Bi2o2se1,D2NR05775A}. Recent computational investigations have examined the microscopic mechanisms governing carrier transport, including electron--phonon scattering and related interactions in Bi$_2$O$_2$Se and Bi$_2$O$_2$Te~\cite{Yuan2026,Chomngam2025,Thongnum2026}. Spectroscopic ellipsometry across the Bi$_2$O$_2$Ch family has revealed composition-dependent optical gaps and distinct temperature-dependent responses~\cite{Liu2024b}. First-principles investigations employing generalized-gradient approximations, hybrid functionals, the modified Becke--Johnson potential, and quasiparticle corrections have explored band-gap evolution, orbital character, and the influence of SOC~\cite{zhang2019,doi:10.1021/acs.nanolett.7b03020,Liu2024,Eremeev2019,Bi2o2se4,Chen2020,Quang2024}. Despite these advances, a compact quantitative description connecting individual orbital interactions to band-edge evolution remains lacking.

Structural deformation offers an additional route to controlling the electronic properties of this family. Previous studies have demonstrated changes in band gaps, band-edge character, and electronic responses under biaxial strain, dimensionality reduction, and pressure~\cite{Hu2021,Pang2021,barron2019,Pereira2018}. Strain-dependent carrier mobility and optical properties have also been investigated, highlighting the relationship between lattice deformation and electronic functionality~\cite{Huang2019,Lou2025}. Studies of Bi lone-pair activity, structural distortion, and lattice anharmonicity further emphasize the importance of local coordination and interlayer interactions~\cite{Bu2020,Yedukondalu2023,Liu2024c,Song2019}. The structural landscape is composition dependent: Bi$_2$O$_2$Se and Bi$_2$O$_2$Te are commonly described within the tetragonal $I4/mmm$ structure, whereas Bi$_2$O$_2$S has a reported lower-symmetry orthorhombic phase~\cite{Eremeev2019,Bi2o2s,PACQUETTE201427,Bu2020}. These findings suggest that the electronic response to structural changes cannot be understood solely from the magnitude of applied strain. Instead, the distinct responses of orbital-energy separations, tilted and axial bonds, and momentum-dependent hopping interactions must also be considered. The challenge is to identify a small set of physically interpretable descriptors that capture how orbital interactions and structural changes affect the band edges, while recognizing that quantitative predictions require calibration against reference electronic-structure calculations.

In this work, we develop an orbital-resolved theoretical framework for understanding and predicting band-edge evolution in Bi$_2$O$_2$Ch (Ch = S, Se, Te), using a common tetragonal $I4/mmm$ reference structure to enable consistent comparisons across the family. Starting from modified Becke--Johnson DFT calculations including SOC, we construct a spinor p-orbital Slater--Koster tight-binding model with fitted distance-dependent hopping functions~\cite{Slater1928}. We combine this description with L\"owdin partitioning to obtain selected-channel analytical descriptors of the electronic structure~\cite{Lowdin1951,Lowdin1962}. Bi--O hybridization is treated perturbatively, while Ch--O hybridization is described through a restricted nonperturbative local star model, reflecting their different effective coupling strengths. These renormalized orbital energies enter an approximate two-level Bi--Ch Hamiltonian with momentum-dependent coupling descriptors at $\Gamma$, $M$, and $X$. The axial-channel descriptors distinguish the contributions of tilted and axial Bi--Ch bonds, while a phenomenological in-plane descriptor retains selected hopping information associated with the valence-related states. This reduced representation distinguishes oxygen-mediated changes in orbital energies from direct Bi--Ch hopping and momentum-dependent interference, allowing their contributions to band-edge evolution to be examined separately.

To connect these analytical descriptors to the actual electronic band edges, we construct compound-specific polynomial calibrations of the conduction- and valence-band energies using equilibrium and strained DFT reference structures. The calibrated relationships are evaluated on additional strain configurations excluded from the band-edge regression, covering both in-plane biaxial and out-of-plane uniaxial deformation. Rather than treating the band gap as an isolated fitted quantity, the resulting description uses physically motivated orbital-energy and hopping descriptors to capture the distinct responses of conduction- and valence-related states. The same analytical construction is applied across all three compounds, while the underlying tight-binding parameters and calibration coefficients remain material specific. The resulting framework connects selected microscopic interactions to quantitative band-edge predictions within the calibrated materials family.

\section{Results}
\label{sec:results}
 
\subsection{Electronic structure evolution across the \texorpdfstring{Bi$_2$O$_2$Ch}{Bi2O2Ch} family}
\label{subsec:dft_bands}

\begin{figure*}[htp]
\centering
\includegraphics[width=\linewidth]{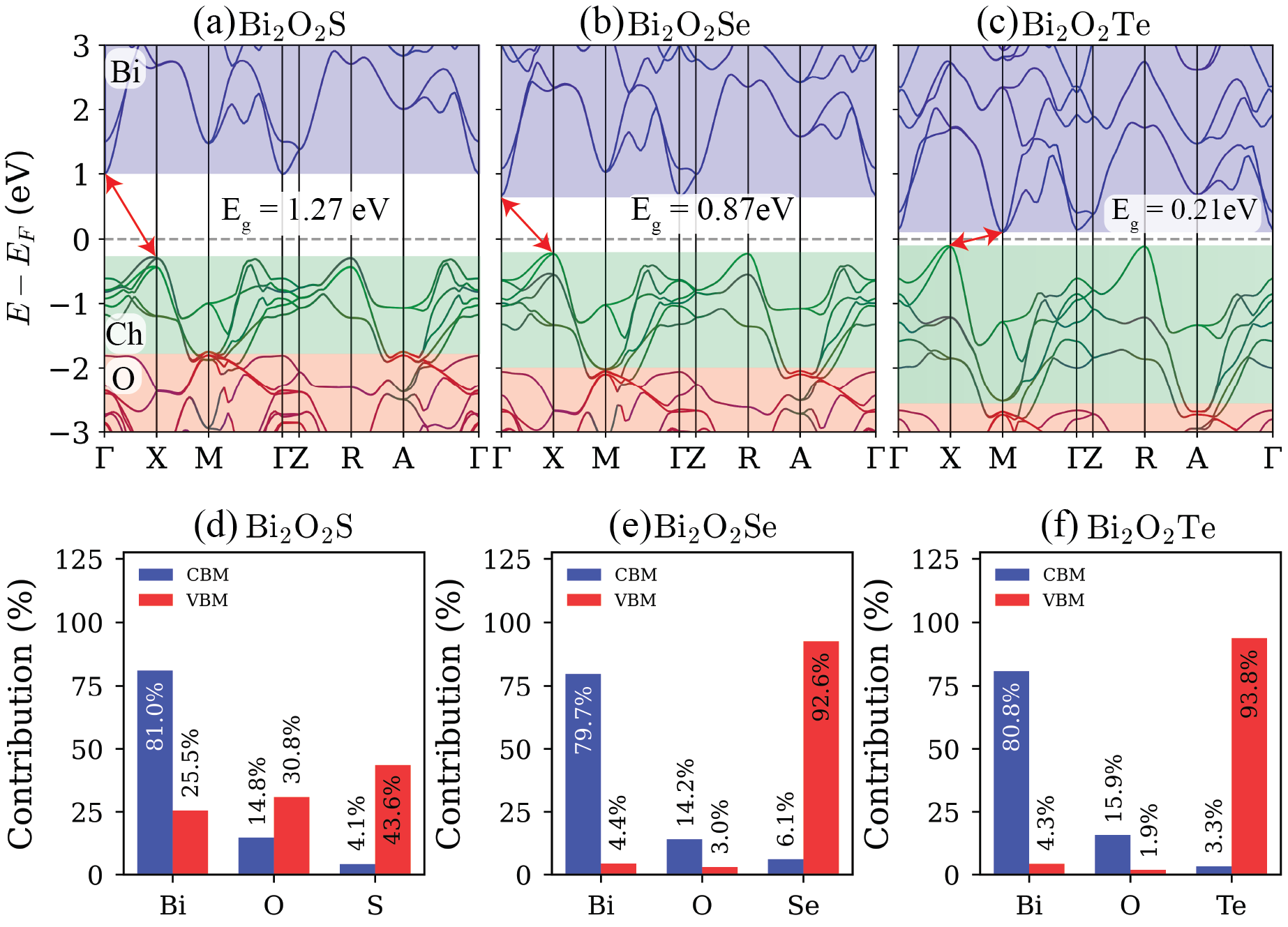}
\caption{{\bf Electronic structure and band-edge orbital character of Bi$_2$O$_2$Ch} (a-c) mBJ+SOC band structures and element-projected densities of states (DOS) for (a) Bi$_2$O$_2$S, (b) Bi$_2$O$_2$Se, and (c) Bi$_2$O$_2$Te. The Fermi level is set to zero energy and is shown by the dashed line. Element-projected contributions are shown in blue for Bi, green for Ch (S, Se, and Te), and red for O. (d--f) Element-projected contributions to the valence band maximum (VBM) and conduction band minimum (CBM) for (d) Bi$_2$O$_2$S, (e) Bi$_2$O$_2$Se, and (f) Bi$_2$O$_2$Te. The CBM retains dominant Bi character across the family, whereas the VBM evolves from mixed Bi--O--S character in Bi$_2$O$_2$S to predominantly chalcogen-derived character in Bi$_2$O$_2$Se and Bi$_2$O$_2$Te. O 2p contributions remain finite at the band edges, consistent with orbital mixing involving the oxygen sublattice.}
\label{fig:band_dos_structures}
\end{figure*}

Figure~\ref{fig:band_dos_structures} shows the electronic band structures and element-projected densities of states of Bi$_2$O$_2$Ch (Ch = S, Se, Te) calculated using the Tran--Blaha modified Becke--Johnson (mBJ) exchange potential~\cite{Kurth2005,tran2009} with spin--orbit coupling (SOC)~\cite{2022quantum}. The band structures are plotted along the high-symmetry path $\Gamma$--X--M--$\Gamma$--Z--R--A--$\Gamma$. All three compounds exhibit indirect band gaps, with the valence band maximum (VBM) located at $X$. The conduction band minimum (CBM) occurs at $\Gamma$ for Bi$_2$O$_2$S and Bi$_2$O$_2$Se but is located at \(M\) for Bi$_2$O$_2$Te. The calculated band gaps decrease from 1.27~eV for Bi$_2$O$_2$S to 0.88~eV for Bi$_2$O$_2$Se and 0.20~eV for Bi$_2$O$_2$Te. Thus, chalcogen substitution is accompanied by progressive band-gap narrowing and a change in the relative ordering of the conduction-band minima at different wave vectors. The calculated lattice parameters and band gaps are in good agreement with available experimental measurements and previous theoretical studies~\cite{singh_bi2o2_dft} (Supplementary Table~S2). In particular, the mBJ+SOC band gaps obtained here are consistent with reported experimental values for Bi$_2$O$_2$S~\cite{Bi2o2s, Koyama1984, doi:10.1021/am5092159, doi:10.1021/acs.jpclett.0c02893, Bi2o2s2}, Bi$_2$O$_2$Se~\cite{D2NR05775A,Bi2o2se, Bi2o2se1, Bi2o2se5, RULEOVA2010299}, and Bi$_2$O$_2$Te~\cite{LUU2015219}. This agreement supports the use of the mBJ+SOC electronic structures as reference data for examining the orbital character of the S$\rightarrow$Se$\rightarrow$Te band-edge evolution.

To identify the atomic origin of the frontier electronic states, Fig.~\ref{fig:band_dos_structures}(d--f) shows the elemental contributions to the VBM and CBM for all three compounds. Two distinct trends emerge. First, the CBM retains a consistently Bi-dominated elemental contribution across the family: the Bi contribution is 81.0\%, 79.7\% and 80.8\% for $\Bis$, $\Bise$ and $\Bite$, respectively, while the O contribution remains nearly constant at 14.8\%, 14.2\% and 15.9\%. The corresponding chalcogen contributions to the CBM are comparatively small, at 4.1\%, 6.1\% and 3.3\%. Although the CBM remains predominantly Bi-derived across the family, these elemental projections do not imply an identical orbital character: the orbital-resolved analysis below distinguishes the contributions of Bi $\mathrm{p}_z$ and $\mathrm{p}_{x,y}$ to these states.

The VBM exhibits a qualitatively different evolution. In $\Bis$, the VBM has mixed Bi, O, and S character, with contributions of 25.5\%, 30.8\%, and 43.6\%, respectively. Upon substitution by Se and Te, the VBM becomes overwhelmingly chalcogen-derived: the Ch contribution increases to 92.6\% in $\Bise$ and 93.8\% in $\Bite$, while the O contribution falls to 3.0\% and 1.9\% and the Bi contribution decreases to 4.4\% and 4.3\%, respectively. This redistribution contrasts with the relatively stable elemental composition of the CBM and indicates that chalcogen substitution affects the valence and conduction edges differently. The increasing chalcogen contribution to the VBM is consistent with the generally higher energies of the chalcogen \(n\mathrm{p}\) orbitals along the S$\rightarrow$Se$\rightarrow$Te series, which can increase their influence on the upper valence manifold. This chemical trend offers a plausible contribution to the band-gap narrowing, although the orbital projections alone do not establish how much of the gap change originates from the VBM versus the CBM.

\begin{figure*}
\centering
\includegraphics[width=0.8\textwidth]{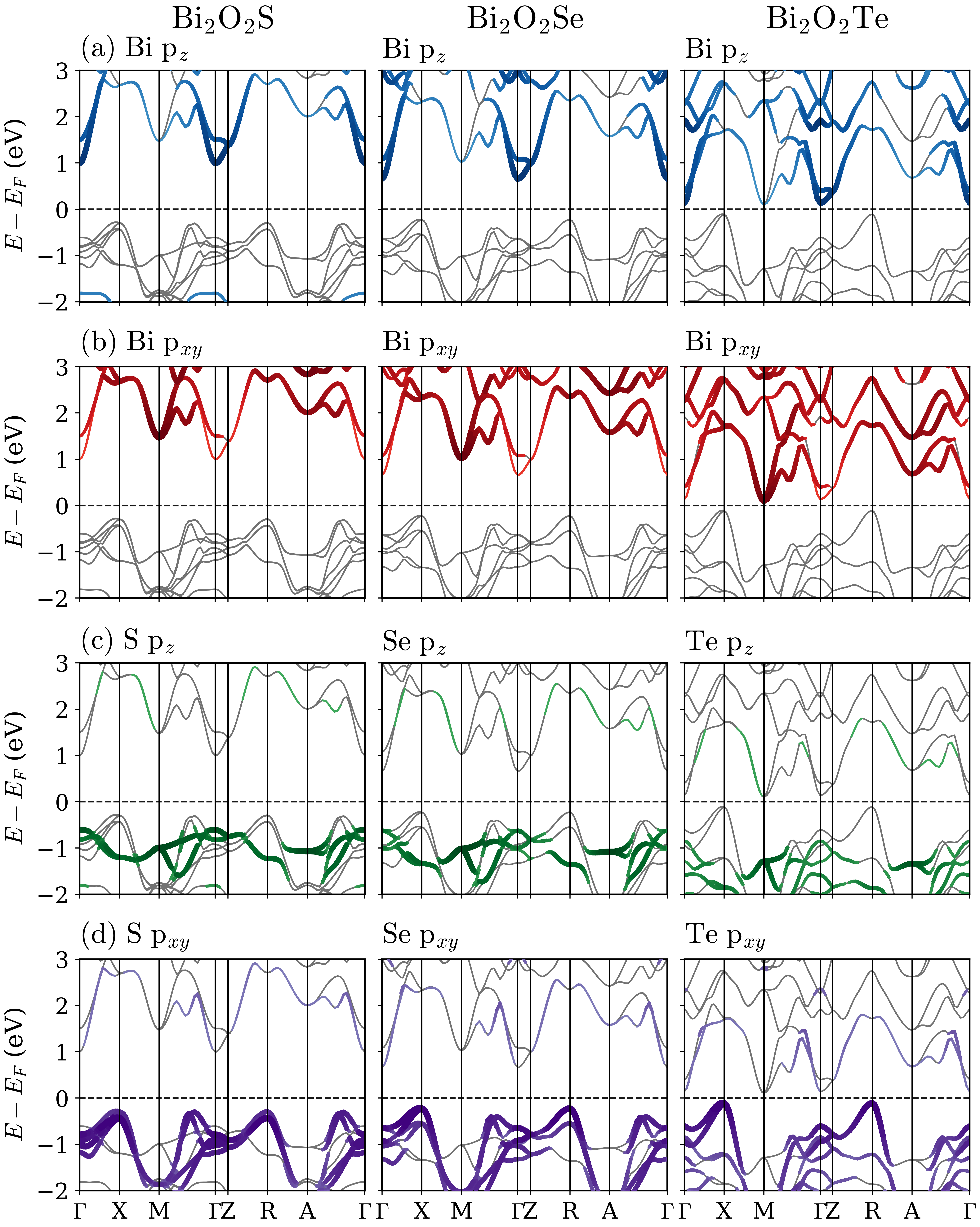}
\caption{{\bf Orbital-resolved electronic band structures of Bi$_2$O$_2$Ch (Ch = S, Se, Te).} The columns show Bi$_2$O$_2$S, Bi$_2$O$_2$Se, and Bi$_2$O$_2$Te, respectively. The rows show the projected contributions from (a) Bi $\mathrm{p}_z$, (b) Bi $\mathrm{p}_{x,y}$, (c) Ch $\mathrm{p}_z$, and (d) Ch $\mathrm{p}_{x,y}$ orbitals. The marker size and color intensity represent the projected orbital weights of the mBJ+SOC electronic states along the high-symmetry path. Energies are referenced to the Fermi level, $E_F$. The projections distinguish the Bi $\mathrm{p}_z$-dominated conduction character near \(\Gamma\), the substantial Bi $\mathrm{p}_{x,y}$ contribution to the lowest conduction state at \(M\) in Bi$_2$O$_2$Te, and the predominance of Ch $\mathrm{p}_{x,y}$ character near the upper valence edge.}
\label{fig:orbital_character_family}
\end{figure*}

To resolve the orbital contributions underlying these elemental trends, Fig.~\ref{fig:orbital_character_family} presents the Bi and Ch $\mathrm{p}_z$ and $\mathrm{p}_{x,y}$ projections across the three compounds. The conduction states near \(\Gamma\) exhibit substantial Bi $\mathrm{p}_z$ character, consistent with the importance of the axial orbital channel. In contrast, the upper valence states show prominent in-plane Ch $\mathrm{p}_{x,y}$ contributions, particularly in Bi$_2$O$_2$Se and Bi$_2$O$_2$Te. The Ch $\mathrm{p}_z$ contributions are concentrated predominantly below the uppermost valence states, whereas Ch $\mathrm{p}_{x,y}$ character is prominent near the VBM. This orbital separation motivates treating the selected axial and in-plane channels differently in our subsequent analysis. An important distinction emerges in Bi$_2$O$_2$Te: although its CBM remains predominantly Bi-derived, the lowest conduction state at \(M\) has substantial Bi $\mathrm{p}_{x,y}$ character, whereas the conduction states near \(\Gamma\) exhibit stronger Bi $\mathrm{p}_z$ character. Thus, the relocation of the CBM across the chalcogen series is accompanied by a change in the orbital composition of the lowest conduction state, not simply a shift in its energy.

Together, these results reveal distinct responses of the valence and conduction edges to chalcogen substitution: the former becomes increasingly chalcogen-dominated, while the latter retains predominantly Bi character but changes its orbital composition and momentum-space location. These observations motivate an examination of how orbital-energy alignment and Bi--Ch and oxygen-mediated hybridization contribute to the band-edge evolution, using the molecular-orbital picture and SK-TB interactions described below.

\subsection{Molecular-orbital interpretation of band-edge formation}
\label{subsec:mo_analysis}

\begin{figure}[htbp]
\centering

{\bfseries \large{(a)}}\\[-2mm]
\includegraphics[width=0.9\linewidth]{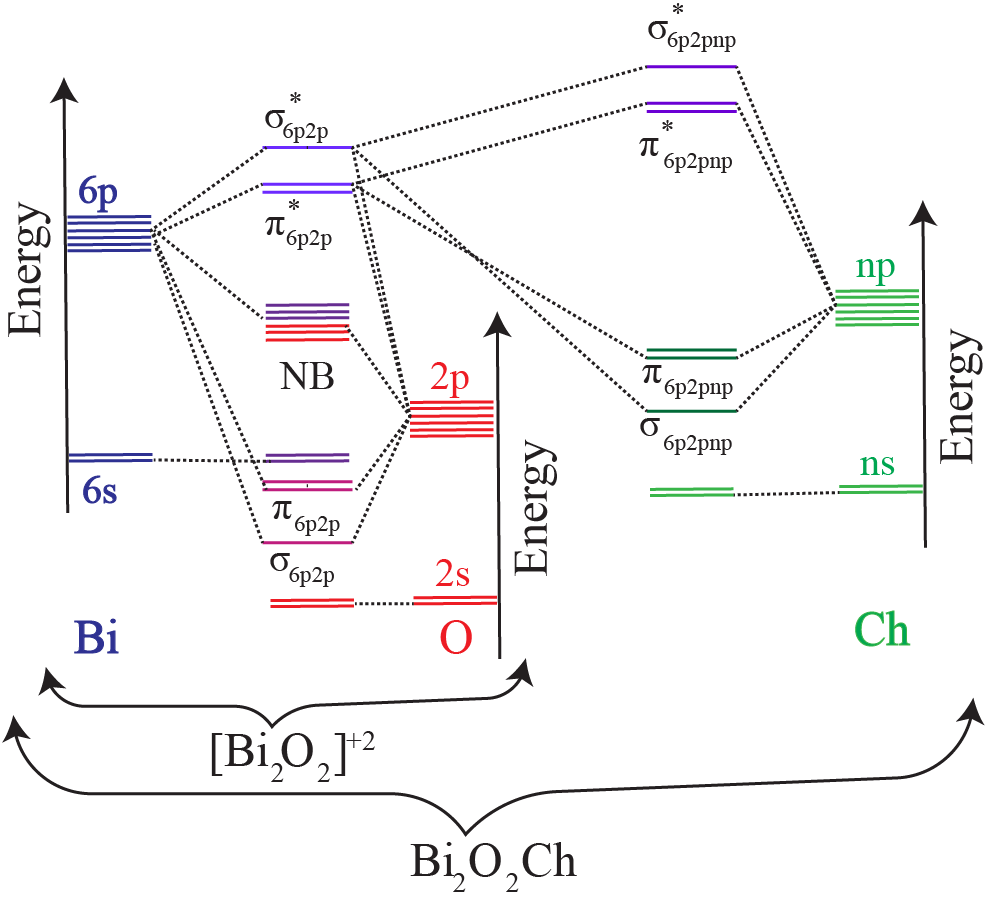}

\vspace{2mm}

{\bfseries \large{(b)}}\\[-2mm]
\includegraphics[width=0.9\linewidth]{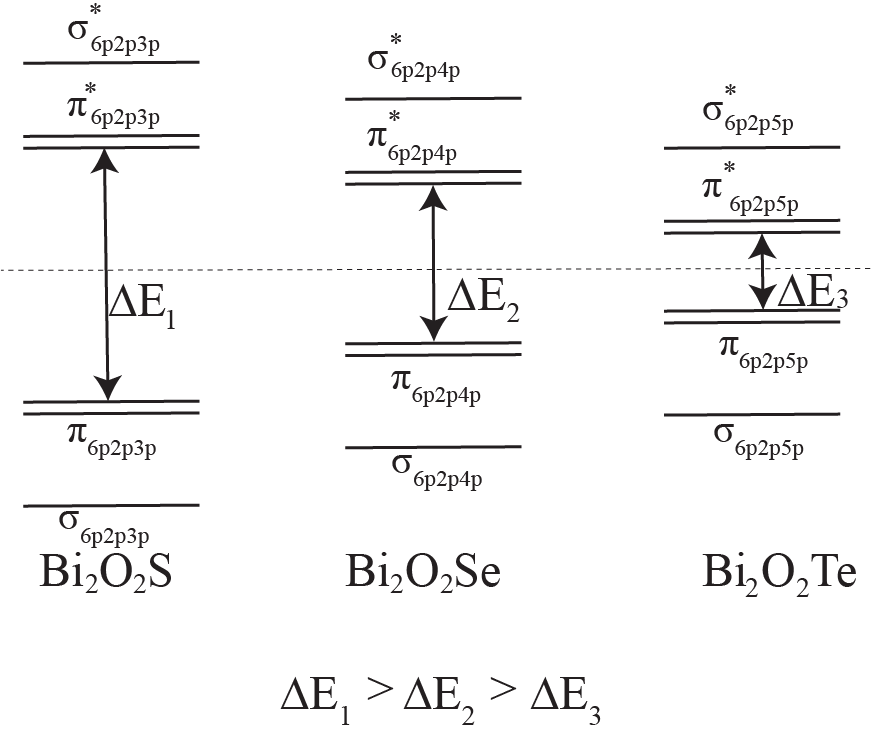}

\caption{{\bf Qualitative molecular-orbital picture of band-edge formation in Bi$_2$O$_2$Ch.} (a) Schematic Bi 6p--O 2p bonding and antibonding
combinations within the [Bi$_2$O$_2$]$^{2+}$ framework and their interaction with chalcogen np orbitals. (b) Schematic evolution of orbital-energy alignment across Bi$_2$O$_2$S, Bi$_2$O$_2$Se, and Bi$_2$O$_2$Te. The diagram illustrates how changes in chalcogen orbital energies and hybridization can contribute to band-gap narrowing. The depicted energy levels are qualitative and are not intended to reproduce the DFT eigenvalues.}
\label{fig:MO_schematic}
\end{figure}

To interpret the distinct conduction- and valence-edge orbital characters identified above, we construct a qualitative molecular-orbital (MO) diagram~\cite{Mo} for Bi$_2$O$_2$Ch, based on local Bi--O and Bi--Ch interactions tuned by the crystal structure (Fig.~\ref{fig:MO_schematic}). The schematic focuses on the Bi--O framework and its coupling to chalcogen-derived states; Ch--O interactions are treated separately in the reduced orbital-energy analysis developed in Methods. In a crystalline solid, combinations of these local orbitals form dispersive bands. The MO diagram therefore provides a qualitative picture of the bonding character that contributes to the valence- and conduction-band manifolds. It does not provide quantitative band energies or resolve the momentum-dependent hybridization captured by the crystalline Hamiltonian.

The construction begins with the [Bi$_2$O$_2$]$^{2+}$ framework. As shown schematically in Fig.~\ref{fig:MO_schematic}(a), Bi 6p and O 2p orbitals hybridize to form bonding and antibonding combinations. The bonding combinations, denoted by $\sigma_{\text{6p2p}}$ and $\pi_{\text{6p2p}}$, are represented at lower energies in the schematic. The antibonding combinations, denoted by $\sigma^*_{\text{6p2p}}$ and $\pi^*_{\text{6p2p}}$, illustrate possible Bi–O orbital mixing in the higher-energy manifold. This picture is consistent with the Bi-dominated conduction edge and its finite oxygen contribution observed in DFT, but the projections alone do not establish the bonding or antibonding character of individual states. The chalcogen np orbitals introduce additional contributions to the upper valence manifold and allow mixing with Bi-centered states through Bi--Ch interactions. The resulting orbital mixing depends on both the relative orbital energies and the geometry-dependent interatomic couplings.

Figure~\ref{fig:MO_schematic}(b) extends this orbital-energy picture across the Bi$_2$O$_2$Ch family. Replacing S with Se and Te changes the energy alignment of the chalcogen np (\(n=3,4,5\)) orbitals relative to Bi-centered states, providing a chemical basis for interpreting the evolving band-edge character. The orbital projections show that the VBM has mixed Bi--O--S character in Bi$_2$O$_2$S but becomes strongly chalcogen-dominated in Bi$_2$O$_2$Se and Bi$_2$O$_2$Te. The generally higher energies of the chalcogen np orbitals from S to Te~\cite{house_inorganic,huheey_inorganic} provide a chemical rationale for their increasing prominence near the valence-band edge. This atomic-level picture is qualitative; the effective crystalline onsite energies and band-edge positions also depend on the bonding environment and orbital mixing. Changes in orbital-energy alignment can also modify Bi--Ch mixing, but the strength and direction of the resulting band-edge shifts depend on the hopping amplitudes, orbital symmetry, and crystal geometry. The MO picture therefore identifies two complementary chemical ingredients relevant to band-edge evolution: orbital mixing involving the Bi–O framework and the changing alignment and coupling of Bi- and Ch-centered states. However, it does not uniquely separate their contributions to the DFT band edges. These interactions are examined more quantitatively through the fitted SK-TB parameters below.

\subsection{Slater--Koster representation of the electronic structure}
\label{subsec:sktb}

\begin{figure*}
\centering
\includegraphics[width=\linewidth]{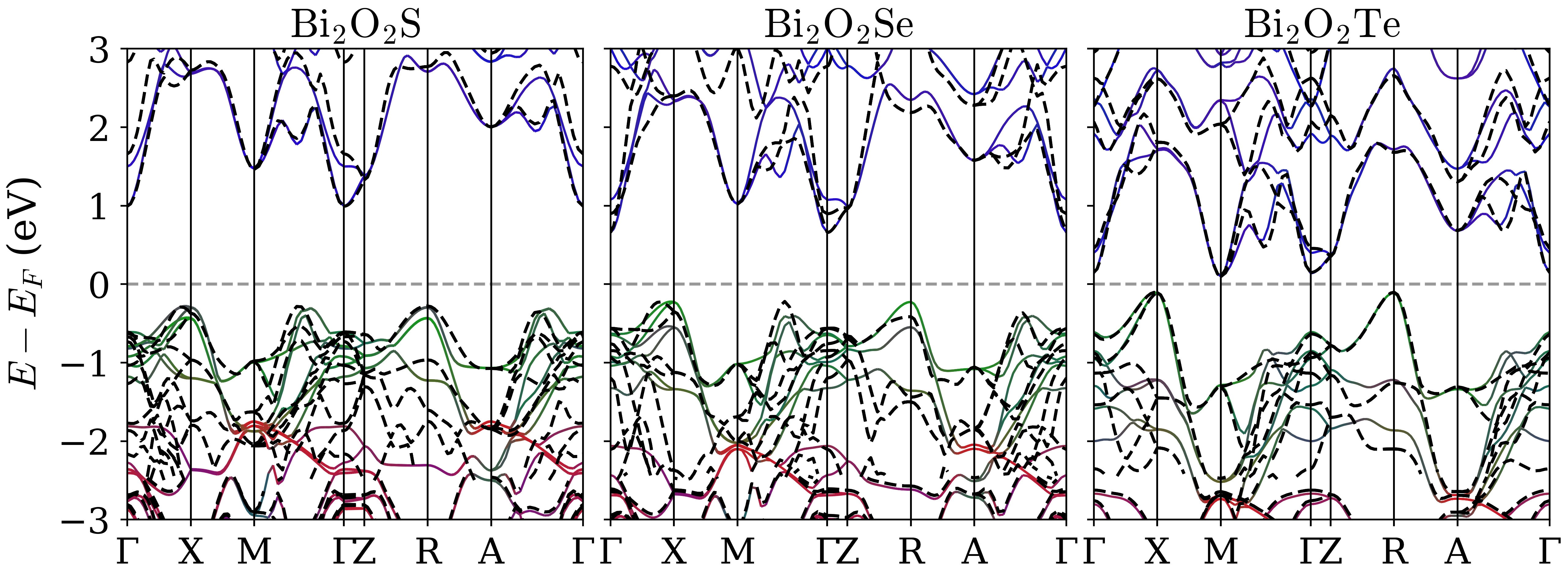}
\caption{{\bf Slater--Koster representation of the electronic structure.} Comparison of mBJ+SOC DFT and fitted Slater--Koster tight-binding (SK-TB) band structures for (a) Bi$_2$O$_2$S, (b) Bi$_2$O$_2$Se, and (c) Bi$_2$O$_2$Te along high-symmetry directions in the Brillouin zone. Colored bands represent DFT orbital projections, with blue, green, and red indicating contributions from Bi, Ch (S, Se, and Te), and O atoms, respectively. Black dashed lines show the fitted SK-TB bands. For visual clarity, only the \(\pm3\)~eV energy window around the band gap is shown, although all 60 bands described in Methods were included in the fitting. The fitted SK-TB bands provide an approximate representation of the DFT dispersions near the band edges and capture the overall narrowing of the band gap across the family. The quantitative fitting errors are discussed in the text.}
\label{fig:sktb_dft_comparison}
\end{figure*}

To connect the DFT band-edge trends with orbital energies and interatomic interactions, we examine the Slater--Koster~\cite{Slater1928, SlaKoNet} tight-binding (SK-TB) representation~\cite{Lima2022, Wang2021} described in Methods. The model explicitly includes Bi 6p, O 2p, and Ch np orbitals, together with spin--orbit coupling and geometry-dependent hopping interactions within the Bi--O--Ch network. By representing the electronic structure in terms of orbital-resolved onsite energies and hopping amplitudes, the SK-TB Hamiltonian provides a microscopic description of how the local chemical environment and interatomic bonding contribute to the formation and dispersion of electronic bands. Figure~\ref{fig:sktb_dft_comparison} compares the fitted SK-TB bands with the mBJ+SOC DFT reference bands across the $\Bich$ family. The fitted model captures the overall band-gap narrowing from $\Bis$ to $\Bite$. It also reproduces the change in the CBM location from $\Gamma$ in $\Bis$ and $\Bise$ to $M$ in $\Bite$, indicating that the parameterized Hamiltonian captures the relative ordering of these competing conduction states. The agreement with the DFT reference is quantified by the root-mean-square error (RMSE) (Eq.~\ref{eq:rmse}), evaluated over the 60-band manifold and 140 sampled $k$ points. The resulting RMSE values are 0.42~eV for $\Bis$, 0.47~eV for $\Bise$, and 0.37~eV for $\Bite$; over the 20 bands closest to the gap (12 valence and 8 conduction), the corresponding values are 0.26, 0.34, and 0.17~eV, respectively. The smaller near-gap errors support the use of the fitted Hamiltonian to investigate the orbital interactions underlying the band-edge trends, while the remaining deviations indicate that it is an approximate representation of the DFT electronic structure.

The fitted SK-TB Hamiltonian contains a large set of onsite energies, SOC parameters, and distance-dependent hopping functions, with the complete parameterization reported in Supplementary Table~S5. Although these parameters collectively describe the electronic structure, their individual values do not directly establish which interactions are most relevant to band-edge evolution. We therefore focus on selected onsite-energy separations and hopping amplitudes evaluated at the equilibrium bond geometries (Table~\ref{tab:key_sk_quantities}). Their physical significance is examined in terms of orbital alignment, bonding geometry, and momentum-dependent contributions, rather than hopping magnitude alone.

\begin{table*}
\caption{\textbf{Selected SK-TB onsite energies and hopping amplitudes relevant to band-edge evolution.} The fitted Bi and Ch p-orbital onsite energies are denoted by \(\varepsilon_{\mathrm{Bi}}\) and \(\varepsilon_{\mathrm{Ch}}\), and their separation is \(\Delta_{\mathrm{Bi-Ch}}=|\varepsilon_{\mathrm{Bi}}-\varepsilon_{\mathrm{Ch}}|\). The Bi--Ch pp\(\sigma\) amplitudes are evaluated separately at the tilted-bond distance \(d_{\mathrm{Bi-Ch}}\) (in) and axial separation \(L_3\) (ax). The other hopping amplitudes are evaluated at the corresponding equilibrium bond lengths. All energies and hopping amplitudes are in~eV. The complete fitted parameter set is provided in Supplementary Table~S5.}
\label{tab:key_sk_quantities}
\centering
\footnotesize
\begin{ruledtabular}
\begin{tabular}{lcccccccc}
Compound &
$\varepsilon_\mathrm{Bi}$ &
$\varepsilon_\mathrm{Ch}$ &
$\Delta_{\mathrm{Bi-Ch}}$ &
$V_{\sigma, \mathrm{in}}^{\mathrm{Bi-Ch}}$ &
$V_{\sigma, \mathrm{ax}}^{\mathrm{Bi-Ch}}$ &
$V_{\sigma}^{\mathrm{Bi-O}}$ &
$V_{\pi}^{\mathrm{Bi-O}}$ &
$V_{\sigma}^{\mathrm{Ch-Ch}}$ \\
&
(eV) &
(eV) &
(eV) &
(eV) &
(eV) &
(eV) &
(eV) &
(eV) \\
\hline
$\Bis$  & $-2.221$ & $-6.572$ & $4.351$ & $1.563$ & $0.240$ & $1.073$ & $-1.240$ & $0.118$ \\
$\Bise$ & $-1.473$ & $-5.828$ & $4.355$ & $0.974$ & $0.132$ & $0.952$ & $-1.104$ & $0.434$ \\
$\Bite$ & $-0.023$ & $-2.922$ & $2.899$ & $1.600$ & $0.221$ & $1.500$ & $-1.127$ & $0.631$ \\
\end{tabular}
\end{ruledtabular}
\end{table*}

The onsite energies provide a quantitative measure of changes in the fitted Bi--Ch orbital-energy alignment across the $\Bich$ family. The Bi--Ch p-state energy separation (\(\Delta_{\mathrm{Bi-Ch}}\)) remains nearly unchanged from $\Bis$ to $\Bise$ (4.351 and 4.355~eV, respectively) but decreases substantially to $2.899$~eV for $\Bite$. For a given orbital-resolved hopping amplitude, a smaller onsite-energy separation generally favors stronger mixing between the corresponding Bi- and Ch-centered states. The reduced separation in $\Bite$ therefore identifies orbital-energy alignment as a potentially important contributor to its electronic structure. At the same time, the nearly unchanged separation between $\Bis$ and $\Bise$, despite their different band gaps, shows that this bare onsite-energy separation alone does not track the observed band-gap evolution. The band edges depend on the full hopping network, SOC, and oxygen-mediated orbital renormalization, motivating the interaction analysis developed below.

Beyond orbital-energy alignment, the fitted hopping amplitudes reveal how the strengths of selected interatomic interactions vary across the chalcogen series. Table~\ref{tab:key_sk_quantities} shows that the tilted-bond Bi--Ch pp$\sigma$ interaction, $V_{\sigma,\mathrm{in}}^{\mathrm{Bi-Ch}}$, has a larger magnitude than the corresponding axial Bi--Ch pp\(\sigma\) interaction for all three compounds. Its values are 1.563, 0.974, and 1.600~eV for S, Se, and Te, respectively, indicating a nonmonotonic variation across the series. Bi--O hopping is also sizable in both the pp$\sigma$ ($V_{\sigma}^{\mathrm{Bi-O}}$) and pp$\pi$ ($V_{\pi}^{\mathrm{Bi-O}}$) channels. The tilted and axial Bi–Ch amplitudes are evaluated at nearest-neighbor bond length $d_\mathrm{Bi-Ch}$ and axial Bi--Ch separation $L_3$, respectively, as defined in Methods. The selected Ch--Ch pp$\sigma$ channel ($V_{\sigma}^{\mathrm{Ch-Ch}}$) is included because of its connection to the chalcogen-derived valence states identified in the DFT projections. The axial Bi--Ch pp$\sigma$ interaction, $V_{\sigma,\mathrm{ax}}^{\mathrm{Bi-Ch}}$, is smaller in magnitude, with values of 0.240, 0.132, and 0.221~eV for S, Se, and Te, respectively. Despite its smaller magnitude, the axial Bi--Ch interaction plays a distinct role at $M$: within the selected axial orbital channel, the tilted-bond contributions cancel through Bloch-phase interference, while the axial contribution remains finite. This illustrates why the importance of a hopping interaction depends not only on its magnitude but also on orbital symmetry and momentum-dependent interference.

Together, the fitted parameters reveal two complementary aspects of the band-edge evolution: the Bi--Ch onsite-energy separation decreases substantially in $\Bite$, while the hopping amplitudes exhibit distinct, channel-dependent trends across the chalcogen series. Neither trend alone provides a complete explanation of the DFT band-edge evolution. The influence of these parameters depends on their orbital geometry, oxygen-mediated hybridization, and momentum-dependent interference. We next examine their distinct bonding contributions before considering their roles in the high-symmetry coupling descriptors.

\subsection{Distinct bonding contributions to band-edge formation}
\label{subsec:bonding_contributions}

The DFT orbital projections and fitted SK-TB parameters provide complementary perspectives on the bonding interactions underlying the electronic structure of the $\Bich$ family. The orbital projections identify the atomic and orbital character of the frontier states, while the fitted Hamiltonian provides information about the local orbital-energy alignments and interatomic hopping interactions that contribute to the electronic structure. Three classes of interactions are particularly relevant to the present analysis: oxygen-mediated hybridization involving Bi- and Ch-centered orbitals, direct Bi--Ch coupling, and interactions within the chalcogen sublattice. Although these contributions are coupled within the full SK-TB Hamiltonian, their distinct orbital and geometric characteristics provide a basis for interpreting the observed band-edge evolution.

Bi--O hybridization contributes to the formation of the Bi-dominated conduction manifold. Within the [Bi$_2$O$_2$]$^{2+}$ framework, Bi 6p and O 2p orbitals interact to produce mixed orbital states, consistent with the qualitative bonding picture in Fig.~\ref{fig:MO_schematic}. The DFT projections show that the CBM retains approximately 80\% Bi character and 14--16\% O character across the three compounds. These contributions are consistent with appreciable Bi--O orbital mixing, although they do not independently establish the bonding or antibonding character of the CBM. The fitted Bi--O pp$\sigma$ and pp$\pi$ hopping amplitudes are also comparable in magnitude, reflecting the importance of the angular dependence of the Bi--O interactions. Ch--O coupling provides an additional hybridization pathway involving chalcogen-centered states. Its influence depends on the relevant orbital-energy separations, hopping amplitudes, and local bonding geometry, and may extend beyond the lower-lying oxygen-containing valence states. Thus, oxygen participates in the orbital interactions relevant to both Bi- and Ch-centered electronic states, even though its projected weight at the band edges varies across the family.

Direct Bi--Ch coupling provides another contribution by mixing Bi- and chalcogen-centered orbitals and influencing their bonding splittings and dispersions. Its effect depends jointly on orbital-energy alignment, hopping amplitudes, and bond orientation. As shown in Table~\ref{tab:key_sk_quantities}, the fitted Bi--Ch onsite-energy separation ($\Delta_{\text{Bi--Ch}}$) decreases substantially in $\Bite$, whereas the direct Bi--Ch hopping amplitudes exhibit nonmonotonic behavior across the chalcogen series. A smaller onsite-energy separation can favor stronger orbital mixing for a given hopping amplitude, but neither the separation nor the hopping magnitude alone establishes the resulting contribution to a particular band edge. Moreover, the tilted and axial Bi--Ch bonds have different orbital orientations, so their contributions to individual hopping matrix elements differ. Their effects on the band dispersions also depend on how the corresponding Bloch phases combine at different wave vectors. This distinction is particularly important because a smaller hopping amplitude can remain relevant at a high-symmetry point where other contributions interfere destructively.

Interactions within the chalcogen sublattice provide an additional contribution to the valence-band dispersion. The prominent Ch p$_{x,y}$ character near the VBM, particularly in $\Bise$ and $\Bite$, motivates examining the in-plane Ch--Ch hopping channel. Its fitted pp$\sigma$ amplitude increases from 0.118~eV in $\Bis$ to 0.434~eV in $\Bise$ and 0.631~eV in $\Bite$, indicating a systematic increase in the magnitude of this selected interaction. However, the resulting contribution to the valence-band dispersion depends on the orbital geometry and the relevant combinations of hopping matrix elements. Together, these findings indicate that the band-edge evolution cannot be attributed to a single onsite-energy trend or hopping interaction. Instead, it points to the combined importance of orbital-energy alignment, oxygen-mediated hybridization, and direct interatomic coupling. The contributions of these interactions depend on orbital geometry and momentum-dependent interference. We next examine how the selected coupling channels enter the high-symmetry descriptors at $\Gamma$, $M$, and $X$.

\subsection{Momentum-dependent structure factors and high-symmetry descriptors}
\label{subsec:structure_factors_results}

The preceding bonding analysis identifies the orbital-energy alignments and interatomic hopping interactions relevant to the frontier electronic states. However, the contribution of a particular hopping interaction to the electronic structure also depends on crystal momentum, because the hopping amplitudes associated with symmetry-related bonds combine with different Bloch phases at different wave vectors. To examine this momentum dependence, we use the selected Bi--Ch orbital channels introduced in Methods. In the approximate two-level representation, the effects of Bi--O and Ch--O hybridization enter through renormalized Bi- and Ch-centered orbital energies, following the selected-channel L\"owdin reduction~\cite{Lowdin1951,Lowdin1962}. SOC is retained through the channel-dependent orbital-energy terms defined in Methods, rather than through the complete spinor coupling structure of the full SK-TB Hamiltonian. The retained direct Bi--Ch interactions are then represented by momentum-dependent coupling terms. This provides a connection between the real-space bonding interactions and the distinct electronic responses at $\Gamma$, $M$, and $X$.

For a selected orbital channel $c$, the underlying Bloch hopping sum is defined as
\begin{equation}
T_c(\mathbf{k})=
\sum_{\mathbf{R}}t_c(\mathbf{R})e^{i\mathbf{k}\cdot\mathbf{R}},
\label{eq:general_structure_factor}
\end{equation}
where $t_c(\mathbf{R})$ denotes the orbital-resolved Bi--Ch hopping matrix element associated with bond displacement $\mathbf{R}$, and $e^{i\mathbf{k}\cdot\mathbf{R}}$ is the corresponding Bloch phase factor. The phase factors determine how hopping contributions from different bonds combine: they may reinforce one another, partially compensate, or cancel entirely, even when the individual hopping amplitudes are appreciable. Thus, the same set of real-space interactions can produce different effective couplings at different points in the Brillouin zone. Using the selected hopping terms and the symmetry-normalized orbital combinations described in Methods, we construct the axial-channel coupling descriptors $\mathbb{S}^{\Gamma}$ and $\mathbb{S}^{M}$, together with an effective in-plane descriptor $\mathbb{S}_{\mathrm{eff}}^{X}$. The corresponding bond geometry is shown in Fig.~\ref{fig:local_coordination}, while the detailed Bloch-phase sums and their validation against the restricted Bloch-basis Hamiltonian are provided in Supplementary Table~S15 and the accompanying analysis.

At $\Gamma$, all Bloch phase factors are unity, so the symmetry-related tilted Bi--Ch bonds contribute constructively to the selected p$_z$--p$_z$ hopping sum, together with the axial Bi--Ch bonds. Each Bi has four tilted Ch neighbors and one axial Ch neighbor, while each Ch has eight tilted and two axial Bi neighbors. For the symmetry-normalized Bi and Ch Bloch orbital combinations considered here, a family of equivalent bonds with identical hopping amplitude \(V\) and constructive Bloch phases contributes \(\sqrt{z_{\mathrm{Bi}}z_{\mathrm{Ch}}}\,V\), where \(z_{\mathrm{Bi}}\) and \(z_{\mathrm{Ch}}\) are the corresponding coordination numbers. This gives $4\sqrt{2}$ for the tilted bonds and $\sqrt{2}$ for the axial bonds. The resulting $\Gamma$-point axial-channel coupling is
\begin{equation}
\mathbb{S}^{\Gamma}
= 4\sqrt{2}\, V_{\mathrm{p}_z,\mathrm{p}_z}^{\mathrm{Bi-Ch}}
(d_{\mathrm{Bi-Ch}})
+ \sqrt{2}\, V_{\mathrm{pp}\sigma}^{\mathrm{Bi-Ch}}(L_3).
\label{eq:ssig_gamma}
\end{equation}
Here, $d_{\mathrm{Bi-Ch}}$ denotes the tilted Bi--Ch bond length and $L_3$ denotes the axial Bi--Ch separation, as defined in Fig.~\ref{fig:local_coordination}. The tilted-bond p$_z$--p$_z$ hopping matrix element is obtained from the Slater--Koster angular dependence~\cite{Slater1928} (Eq.~\ref{eq:sk_hopping_matrix_element}):
\begin{align*}
V_{\mathrm{p}_z,\mathrm{p}_z}^{\mathrm{Bi-Ch}}
(d_{\mathrm{Bi-Ch}})
&=
\left(\frac{L_1}{d_{\mathrm{Bi-Ch}}}\right)^2
V_{\mathrm{pp}\sigma}^{\mathrm{Bi-Ch}}
(d_{\mathrm{Bi-Ch}})\\
&+
\left[
1-\left(\frac{L_1}{d_{\mathrm{Bi-Ch}}}\right)^2
\right]
V_{\mathrm{pp}\pi}^{\mathrm{Bi-Ch}}
(d_{\mathrm{Bi-Ch}}).
\end{align*}
The axial term $V_{\mathrm{pp}\sigma}^{\mathrm{Bi-Ch}}(L_3)$ is evaluated at $L_3$ using the fitted distance-dependent SK function (Eq.~\ref{eq:cheb_sk}), rather than an assumed inverse-square scaling law. Consequently, $\mathbb{S}^{\Gamma}$ depends on both the bond lengths and the orientations of the relevant orbitals. Although all Bloch phase factors are unity at $\Gamma$, the signed tilted- and axial-bond hopping contributions can reinforce or partially compensate one another. This distinction is important because constructive Bloch phases do not necessarily imply an increase in the magnitude of the total coupling.

At $M=(\pi/a,\pi/a,0)$, the Bloch phase factors associated with the symmetry-related tilted Bi--Ch bonds have alternating signs. For the selected diagonal p$_z$--p$_z$ channel, these contributions cancel, while the axial-bond contribution remains finite. The corresponding structure factor reduces to
\begin{equation}
\mathbb{S}^{M} = \sqrt{2}\,V_{\mathrm{pp}\sigma}^{\mathrm{Bi-Ch}}(L_3).
\label{eq:ssig_m}
\end{equation}
Comparison of Eqs.~\ref{eq:ssig_gamma} and~\ref{eq:ssig_m} reveals a key physical distinction: the $\Gamma$-point coupling combines tilted and axial Bi--Ch hopping contributions, whereas the selected $M$-point coupling isolates the axial hopping term. This makes $\mathbb{S}^{M}$ particularly useful for examining the influence of the axial Bi--Ch geometry. However, while $\mathbb{S}^{M}$ depends only on the axial hopping within the selected channel, the associated analytical energy $E_M$ also depends on the renormalized Bi and Ch orbital energies, which can vary with the local bonding environment and strain. Moreover, $E_M$ is an axial-channel descriptor rather than a direct representation of the actual DFT conduction state at $M$. This distinction is particularly relevant for $\Bite$, where the lowest DFT conduction state at $M$ exhibits substantial Bi p$_{x,y}$ character (Fig.~\ref{fig:orbital_character_family}), whereas $E_M$ is constructed from the axial p$_z$ channel. Thus, $E_M$ provides information about the selected axial coupling and its associated orbital-energy alignment, rather than reproducing the orbital character of the physical $M$-point CBM.

At $X=(\pi/a,0,0)$, the contributions from the four tilted Bi--Ch bonds likewise cancel in the selected diagonal in-plane p$_y$--p$_y$ Bloch sum. However, the orbital-resolved DFT results show substantial Ch p$_{x,y}$ contributions to the upper valence states, particularly in $\Bise$ and $\Bite$ (Fig.~\ref{fig:orbital_character_family}). To retain sensitivity to the selected Bi--Ch $\pi$-hopping scales relevant to the in-plane orbital channel, we therefore introduce the effective coupling descriptor
\begin{equation}
\mathbb{S}_{\mathrm{eff}}^{X} = 2\sqrt{2}\,\left|V_{\mathrm{pp}\pi}^{\mathrm{Bi-Ch}}(d_{\mathrm{Bi-Ch}})\right|+\sqrt{2}\,\left|
V_{\mathrm{pp}\pi}^{\mathrm{Bi-Ch}}(L_3)\right|
\label{eq:spi}
\end{equation}
The first term represents a phenomenological measure of the tilted-bond $\pi$-hopping scale, while the second retains the magnitude of the axial-bond $\pi$ contribution. Unlike the selected axial-channel expressions at $\Gamma$ and $M$, Eq.~\ref{eq:spi} is not an exact diagonal-channel Bloch matrix element at $X$. In particular, the nonzero tilted-bond contribution and the absolute-value construction are modeling choices intended to retain information about the selected in-plane hopping amplitudes, even though their corresponding diagonal Bloch sum cancels. The physical motivation for this descriptor comes from the in-plane orbital character of the valence states, while its quantitative usefulness is assessed through the subsequent band-edge calibration and validation. Because SOC can mix axial and in-plane orbital characters in the full spinor Hamiltonian, the selected in-plane descriptor does not explicitly resolve all SOC-induced mixing near the valence edge.

Together, Eqs.~\ref{eq:ssig_gamma}--\ref{eq:spi} show how orbital geometry and Bloch-phase interference distinguish the selected high-symmetry coupling channels. The first two expressions follow the normalized axial-channel construction, whereas the effective $X$-point expression retains selected in-plane hopping information through a phenomenological approximation. When combined with the channel-dependent renormalized Bi and Ch orbital energies in the approximate two-level Hamiltonian (Eq.~\ref{eq:two_level_hamiltonian}), these couplings yield the analytical energies $E_\Gamma$, $E_M$, and $E_X$ defined in Methods (Eqs.~\ref{eq:EG}--\ref{eq:EX}). The upper axial-channel branches at $\Gamma$ and $M$ provide conduction-related descriptors, while the lower selected in-plane branch at $X$ provides the valence-related descriptor. These quantities are not direct replacements for the DFT band-edge eigenvalues. Instead, they provide physically motivated measures that retain selected information about orbital-energy alignment, oxygen-mediated renormalization, and momentum-dependent Bi--Ch interactions. Their equilibrium values and relationships to the DFT band edges are examined in the following subsection.

\subsection{Descriptor framework for band-edge prediction}
\label{subsec:descriptor_framework_results}

The preceding analyses establish the physical basis for constructing compact, interaction-sensitive descriptors of the band edges. The orbital-resolved DFT results identify the relevant frontier-state character, the molecular-orbital picture provides a qualitative interpretation of the bonding, and the fitted SK-TB Hamiltonian supplies the orbital energies and hopping interactions. The selected orbital interactions are then combined through the approximate two-level Hamiltonian introduced in Methods (Eq.~\ref{eq:two_level_hamiltonian}), in which oxygen-mediated hybridization modifies the effective Bi and Ch orbital energies and the retained Bi--Ch hoppings determine the momentum-dependent coupling. This construction brings together the orbital character, bonding geometry, and fitted microscopic interactions in three analytical energy descriptors, $\EG$, $\EM$, and $\EX$. As defined in Methods (Eqs.~\ref{eq:EG}--\ref{eq:EX}), $\EG$ and $\EM$ are the upper eigenvalue branches of the selected axial channel at $\Gamma$ and $M$, respectively, whereas $\EX$ is the lower branch of the effective in-plane channel at $X$. The two axial descriptors contain different combinations of Bi--Ch hopping contributions, while the in-plane descriptor incorporates the selected valence-related orbital energies and effective coupling. The channel-dependent orbital energies also include the approximate SOC contributions specified in Methods, without retaining the complete spinor mixing of the full SK-TB Hamiltonian. Their significance lies in retaining physically motivated information about orbital-energy alignment and bonding geometry, rather than directly reproducing individual DFT band-edge eigenvalues. The equilibrium descriptor values, together with the in-plane channel center $\bar{e}_{xy}$ and the corresponding DFT band-edge energies, are summarized in Table~\ref{tab:tb_eigenvalues}.

\begin{table}[tp]
\caption{\textbf{Equilibrium analytical band-edge descriptors and DFT reference band-edge energies for Bi$_2$O$_2$Ch.} The quantities $\EG$, $\EM$, $\EX$, and $\bar{e}_{xy}$ are obtained from the reduced orbital-channel model. The DFT CBM and VBM energies are included as reference values for the subsequent calibration. The analytical descriptors are not identified directly with DFT eigenvalues.
All energies are in eV.}
\label{tab:tb_eigenvalues}
\begin{ruledtabular}
\begin{tabular}{lrrrrrr}
 & $\EG$ & $\EM$ & $\EX$ & $\bar{e}_{xy}$
 & $E_{\mathrm{CBM}}^{\mathrm{DFT}}$
 & $E_{\mathrm{VBM}}^{\mathrm{DFT}}$ \\
\hline
$\Bis$  & -1.69 & -1.99 & -6.35
        & -3.71 & +0.99 & -0.28 \\
$\Bise$ & -1.25 & -1.27 & -5.39
        & -2.72 & +0.66 & -0.22 \\
$\Bite$ & +1.92 & +0.16 & -1.42
        & -0.31 & +0.10 & -0.11 \\
\end{tabular}
\end{ruledtabular}
\end{table}

The equilibrium descriptors reveal how the balance of the selected orbital interactions differs across the chalcogen family. In $\Bis$, the axial-channel energies are $\EG=-1.69$~eV and $\EM=-1.99$~eV, separated by approximately 0.30~eV. This separation increases substantially to approximately 1.76~eV in $\Bite$, where $\EG=1.92$~eV and $\EM=0.16$~eV. By contrast, $\Bise$ exhibits nearly coincident axial descriptors, with $\EG=-1.25$~eV and $\EM=-1.27$~eV. Because both descriptors share the same renormalized axial-channel center and half-detuning, their energy difference is governed by the distinct magnitudes of the corresponding Bi--Ch couplings, as follows from Eqs.~\ref{eq:EG} and~\ref{eq:EM}. Thus, the magnitudes of the couplings determine the separation between the two axial descriptor energies for a given compound, while the renormalized orbital-energy alignment influences their absolute values and their sensitivity to coupling changes. The different hopping contributions are given by Eqs.~\ref{eq:ssig_gamma} and~\ref{eq:ssig_m}. These descriptor separations should not be interpreted as the energy separations between the actual DFT conduction valleys.

The near-degeneracy in $\Bise$ provides a particularly useful example of how signed hopping contributions influence the analytical energies. At $\Gamma$, the tilted-bond contribution to the selected axial coupling is approximately $-0.52$~eV, while the axial-bond contribution is approximately $+0.19$~eV. Their partial compensation gives $\mathbb{S}^{\Gamma}\approx-0.33$~eV. At $M$, the selected tilted-bond contributions cancel through Bloch-phase interference, leaving $\mathbb{S}^{M}\approx+0.19$~eV. Although the two couplings contain different bonding information, their magnitudes are small relative to the axial-channel half-detuning, $\dz\approx2.23$~eV. In this regime, the upper-branch eigenvalue depends only weakly on changes in the coupling magnitude relative to the detuning, so the two distinct hopping combinations produce similar analytical energies. Consequently, $\EG\approx-1.25$~eV and $\EM\approx-1.27$~eV (Eqs.~\ref{eq:EG} and~\ref{eq:EM}). This example illustrates how orbital-energy detuning and the interference of signed hopping contributions jointly determine the reduced-model descriptors. The corresponding equilibrium orbital energies, hopping contributions, and analytical eigenvalues are reported in Supplementary Table~S10. Importantly, this near-degeneracy is a feature of the selected axial-channel representation; it does not establish a degeneracy or strain-induced crossover of the actual DFT conduction valleys.

The in-plane descriptors provide complementary information about the valence-related orbital channel. The analytical energy $\EX$ increases from $-6.35$~eV in $\Bis$ to $-5.39$~eV in $\Bise$ and $-1.42$~eV in $\Bite$, while the corresponding channel center $\bar{e}_{xy}$ changes from $-3.71$ to $-2.72$ and $-0.31$~eV, respectively (Table~\ref{tab:tb_eigenvalues}). The center $\bar{e}_{xy}$ represents the average of the selected renormalized Bi and Ch in-plane orbital energies, whereas $\EX$ additionally depends on their half-detuning and the effective Bi--Ch coupling at $X$ (Eq.~\ref{eq:EX}). These quantities therefore encode complementary aspects of the selected in-plane channel: its overall orbital-energy position and its energy splitting arising from detuning and effective coupling. Because the effective $X$-point coupling varies nonmonotonically across the family (Supplementary Table~S10--~S13), the systematic increase in $\EX$ cannot be attributed solely to stronger Bi--Ch hopping. Instead, it reflects the combined changes in the renormalized orbital energies and effective coupling. This behavior is consistent with the evolution toward predominantly chalcogen-derived valence states identified in the orbital-resolved DFT results (Fig.~\ref{fig:orbital_character_family}), although it does not uniquely determine the microscopic contributions to the actual DFT VBM.

The distinct bonding information retained by these descriptors also provides a physical basis for describing their responses to strain. Biaxial strain modifies the in-plane components and orientations of the tilted Bi--Ch bonds, whereas out-of-plane strain changes the axial separation $L_3$ and can also alter the tilted-bond geometry through internal structural relaxation. Both deformation modes may additionally modify the oxygen-mediated hybridization and resulting effective channel energies. Consequently, $\EG$, $\EM$, and $\EX$ have coupled structural sensitivities rather than being associated exclusively with individual strain directions. For example, although the off-diagonal $M$-point coupling isolates the selected axial hopping contribution, the corresponding energy $\EM$ also depends on the strain-dependent renormalized channel energies. The structural and descriptor variations under biaxial and out-of-plane strain are documented in Supplementary Tables~S11--~S13. This combination of shared orbital-energy dependence and distinct hopping contributions motivates retaining multiple descriptors in the calibrated model.

Having established the physical content and material-dependent behavior of the analytical descriptors, we next use them to construct quantitative predictions of the DFT band edges. As shown in Table~\ref{tab:tb_eigenvalues}, the analytical energies differ from the corresponding DFT CBM and VBM energies. This is expected because the reduced model retains selected orbital channels, approximate oxygen-mediated corrections, and effective coupling terms rather than the complete spinor SK-TB Hamiltonian. The sensitivity analysis in the Supplementary Information further shows that the local star-graph and energy-dependent resolvent self-energies cannot be compared directly without accounting for their different energy arguments and Bloch-coherent coupling conventions. Consequently, differences between these corrections should not be attributed solely to omitted orbital interactions. The descriptors therefore provide interaction-sensitive inputs, but an additional calibration is needed to account empirically for the energy differences and omitted interactions. We introduce compound-specific calibration functions that map these descriptors onto the DFT reference band edges. The calibration procedure and its numerical implementation are described in Methods section.

For the conduction-band minimum, we combine the two axial-channel energies $\EM$ and $\EG$ with quadratic and mixed deviations from their equilibrium values:
\begin{align}
E_{\mathrm{CBM}}^{\mathrm{pred}} ={}&
n_1\EM+n_2\EG
+n_3(\EG-\EG^0)^2 \notag\\
&+n_4(\EG-\EG^0)(\EM-\EM^0)+n_5.
\label{eq:cbm_formula}
\end{align}
Here, $E_{\mathrm{CBM}}^{\mathrm{pred}}$ denotes the calibrated conduction-band minimum energy, while $\EG$ and $\EM$ are the analytical axial-channel energy descriptors defined in Methods (Eqs.~\ref{eq:EG} and~\ref{eq:EM}). The quantities $\EG^0$ and $\EM^0$ denote their values at the equilibrium geometry of the corresponding compound. The coefficients $n_1$ and $n_2$ are dimensionless linear calibration parameters, $n_3$ and $n_4$ have units of eV$^{-1}$ and account for quadratic and mixed descriptor deviations, respectively, and $n_5$ is an energy offset in eV. The linear terms combine information from the two axial-channel descriptors, which retain different tilted- and axial-bond hopping contributions (Eqs.~\ref{eq:ssig_gamma} and~\ref{eq:ssig_m}). The quadratic term allows a nonlinear response to changes in $\EG$, while the mixed term accommodates correlated changes in $\EG$ and $\EM$ under structural deformation. These terms provide flexibility within the calibrated strain range without assigning the fitted coefficients to individual microscopic interactions or assuming that either descriptor directly represents a particular DFT conduction valley.

For the valence-band maximum, the calibration combines the selected in-plane analytical energy $\EX$ with the corresponding renormalized channel center $\bar{e}_{xy}$:
\begin{equation}
E_{\mathrm{VBM}}^{\mathrm{pred}}
= m_1\EX
+m_2(\EX-E_X^0)^2
+m_3\bar{e}_{xy}+m_4.
\label{eq:vbm_formula}
\end{equation}
Here, $E_{\mathrm{VBM}}^{\mathrm{pred}}$ denotes the calibrated valence-band maximum energy, and $\EX$ is the analytical in-plane descriptor defined in Methods (Eq.~\ref{eq:EX}). The quantity $E_X^0$ denotes its equilibrium value, while $\bar{e}_{xy}$ is the average of the renormalized Bi and Ch in-plane orbital energies defined in the two-level Hamiltonian (Eq.~\ref{eq:two_level_hamiltonian}). The coefficients $m_1$ and $m_3$ are dimensionless linear calibration parameters, $m_2$ has units of eV$^{-1}$ and describes the quadratic deviation of $\EX$ from equilibrium, and $m_4$ is an energy offset in eV. The combination of $\EX$ and $\bar{e}_{xy}$ retains information about both the selected in-plane orbital-energy alignment and the effective Bi--Ch coupling at $X$. The quadratic term accommodates nonlinear changes in the valence-related descriptor over the calibrated strain range, without assigning those changes to a unique microscopic mechanism.

The predicted signed band-edge separation is obtained from the difference between the calibrated conduction- and valence-band-edge energies:
\begin{equation}
E_{\mathrm{gap}}^{\mathrm{pred}}
=E_{\mathrm{CBM}}^{\mathrm{pred}}-E_{\mathrm{VBM}}^{\mathrm{pred}}.
\label{eq:predicted_bandgap}
\end{equation}
Here, $E_{\mathrm{gap}}^{\mathrm{pred}}$ is the predicted signed band-edge separation, obtained as the difference between the calibrated CBM and VBM energies. Positive values correspond to an energy separation, whereas negative values indicate overlap of the identified conduction and valence manifolds. The same calibration functional forms are used for all three compounds, but the coefficients $n_i$ and $m_i$ are determined independently for $\Bis$, $\Bise$, and $\Bite$. The resulting coefficients and equilibrium reference values are reported in Tables~\ref{tab:cbm_coeffs} and~\ref{tab:vbm_coeffs}, respectively. The descriptor inputs are derived from the fitted microscopic orbital interactions, whereas the calibration coefficients are empirical parameters that account for the relationship between these descriptors and the DFT band edges. Consequently, individual coefficient values should not be interpreted as direct measures of particular hopping interactions or as evidence of a specific band-edge switching mechanism.

As described in Methods, the calibration uses seven DFT reference structures per compound: the equilibrium geometry, four biaxially strained structures at $\pm1\%$ and $\pm3\%$, and two out-of-plane strained structures at $\pm2\%$. For each compound, the equilibrium DFT CBM and VBM energies impose exact calibration constraints that determine the intercepts $n_5$ and $m_4$, conditional on the other fitted coefficients. The remaining coefficients are determined from the six non-equilibrium calibration structures using unweighted ordinary least squares without regularization. Four additional structures per compound, corresponding to biaxial strain of $\pm2\%$ and out-of-plane strain of $\pm1\%$, are excluded from the band-edge calibration and reserved for validation. These structures test within-compound interpolation over the sampled strain range, rather than extrapolation or transfer to unseen compounds. The DFT energy-reference convention and the distinction between the calibration and held-out structures are detailed in Methods.

\begin{figure*}[tp]
  \centering
  \includegraphics[width=\linewidth]{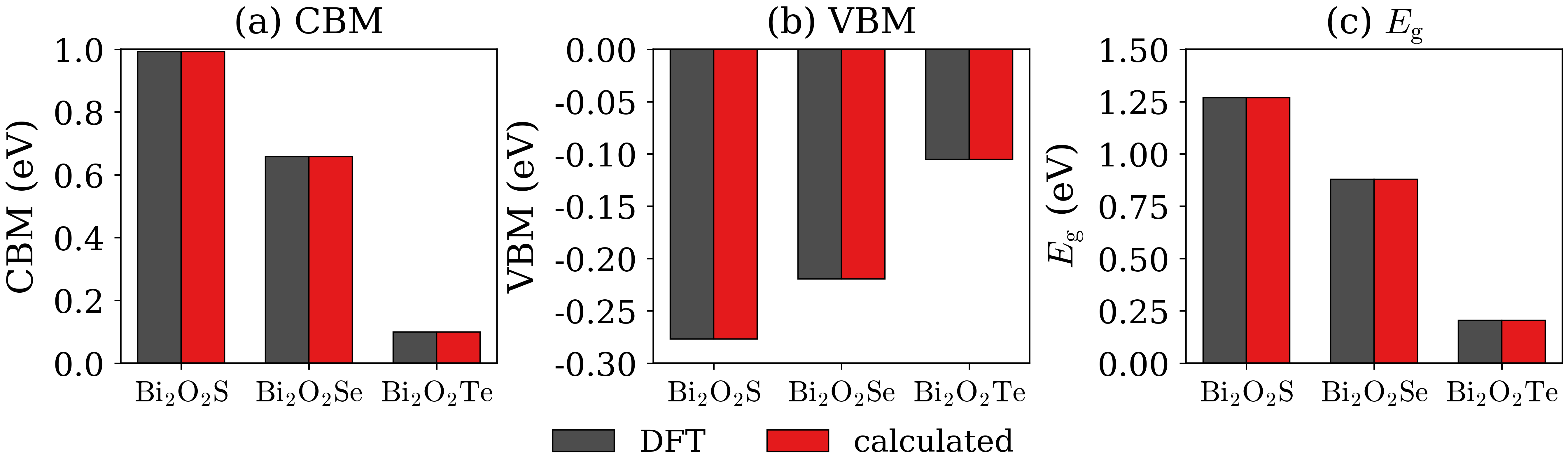}
  \caption{{\bf Equilibrium calibration of the band edges and band gap for Bi$_2$O$_2$Ch.} Comparison of mBJ+SOC DFT reference values and calibrated descriptor-model results for (a) the CBM, (b) the VBM, and (c) the band gap at equilibrium. Gray bars represent DFT values and blue bars represent calibrated values. The agreement at equilibrium follows from the calibration intercept constraints and is not an independent validation of predictive accuracy. All energies are in eV.}
  \label{fig:cal_vs_dft}
\end{figure*}

Figure~\ref{fig:cal_vs_dft} and Table~\ref{tab:eq0_comparison} compare the calibrated CBM, VBM, and band gap with their DFT reference values at equilibrium. Because the intercepts $n_5$ and $m_4$ enforce the equilibrium CBM and VBM reference energies, the zero equilibrium residual is obtained by construction. This agreement therefore verifies the calibration constraint rather than independently establishing predictive accuracy. The predictive performance of the framework is assessed in the following subsection using the held-out strained structures.

\begin{table} [tp]
\caption{{\bf Equilibrium DFT and calibrated descriptor-model band-edge energies and band gaps for Bi$_2$O$_2$Ch.} Values for the CBM, VBM, and fundamental band gap are reported in meV. The difference $\Delta$ is defined as the calibrated value minus the corresponding DFT reference. Zero calibration residuals follow from the enforced equilibrium constraints. Values are rounded independently from the underlying calculations.}
\label{tab:eq0_comparison}
\scriptsize
\setlength{\tabcolsep}{3pt}
\begin{ruledtabular}
\begin{tabular}{lrrrrrrrrr}
 & \multicolumn{3}{c}{CBM} &
   \multicolumn{3}{c}{VBM} &
   \multicolumn{3}{c}{$E_g$} \\
 & DFT & TB-cal & $\Delta$
 & DFT & TB-cal & $\Delta$
 & DFT & TB-cal & $\Delta$ \\
\hline
$\Bis$  & 992 & 992 & 0  & -277 & -277 & 0 & 1269 & 1269 & 0  \\
$\Bise$ & 659 & 659 & 0  & -220 & -220 & 0 & 878  & 878  & 0  \\
$\Bite$ & 99  & 99  & 0  & -105 & -105 & 0 & 204  & 204  & 0  \\
\end{tabular}
\end{ruledtabular}
\end{table}

\subsection{Strain-dependent band-edge prediction and validation}
\label{subsec:biaxial_accuracy}

Having established the microscopic basis of the analytical descriptors and their calibration to equilibrium and strained DFT reference structures, we now evaluate their ability to describe band-gap changes under biaxial and out-of-plane deformation. These two deformation modes modify the Bi--Ch bonding geometry differently, providing a useful test of whether the selected orbital-energy and hopping descriptors retain sufficient structural information to capture distinct electronic responses. The same compound-specific calibration coefficients (Tables~\ref{tab:cbm_coeffs} and~\ref{tab:vbm_coeffs}) are applied to both strain modes, using the band-edge prediction equations defined in Eqs.~\ref{eq:cbm_formula}--\ref{eq:predicted_bandgap}. As detailed in Methods, the calibration includes equilibrium, biaxial $\pm1\%$ and $\pm3\%$, and out-of-plane $\pm2\%$ structures for each compound. The intermediate biaxial strains of $\pm2\%$ and $c$-axis strains of $\pm1\%$ are reserved for evaluating the calibrated model. These held-out geometries test interpolation within the sampled strain range and across two deformation modes already represented in calibration. They were excluded from the band-edge calibration but not from the earlier Stage-2 SK-TB fitting procedure.

The mBJ+SOC DFT reference calculations reveal markedly different band-gap responses to the two deformation modes (Supplementary Tables~S16 and~S17). Under biaxial strain, the band gaps of $\Bis$ and $\Bise$ decrease with increasing tensile strain. For $\Bis$, the gap changes from 1.446~eV at $-3\%$ compression to 0.979~eV at $+3\%$ tension, while the corresponding $\Bise$ gap decreases from 1.133 to 0.570~eV. These trends indicate substantial tunability of the electronic gap through changes in the in-plane bonding geometry. The response of $\Bite$ is more complex: its gap reaches only 0.008~eV under $-3\%$ compression, increases to approximately 0.204~eV near equilibrium, and decreases again under tension, with a signed band-edge separation of $-0.064$~eV at $+3\%$. The very small gap in compressively strained $\Bite$ indicates proximity to a gap-closing regime, while the negative signed separation under tensile strain indicates overlap of the relevant valence and conduction manifolds. Neither observation alone establishes orbital band inversion or a topological phase transition. Confirming a topologically nontrivial state would require additional analysis, such as a $\mathbb{Z}_2$ invariant or an appropriate symmetry-based topological diagnostic~\cite{Wang2018}.

Under $c$-axis strain, the DFT responses are generally smaller but remain material dependent (Supplementary Table~S17). The $\Bis$ gap increases from 1.150~eV at $-2\%$ to 1.349~eV at $+2\%$, whereas the $\Bise$ gap varies more weakly, between approximately 0.864 and 0.894~eV. In contrast, $\Bite$ exhibits a pronounced gap reduction under $c$-axis tension, decreasing from 0.229~eV at $-2\%$ to 0.066~eV at $+2\%$. These contrasting responses show that the electronic consequences of out-of-plane deformation differ across the chalcogen family. They are consistent with the model's inclusion of both geometry-dependent hopping and renormalized orbital-energy contributions, although the gap trends alone do not uniquely identify their individual contributions.

\begin{figure*}[tp]
  \centering
  \includegraphics[width=\linewidth]{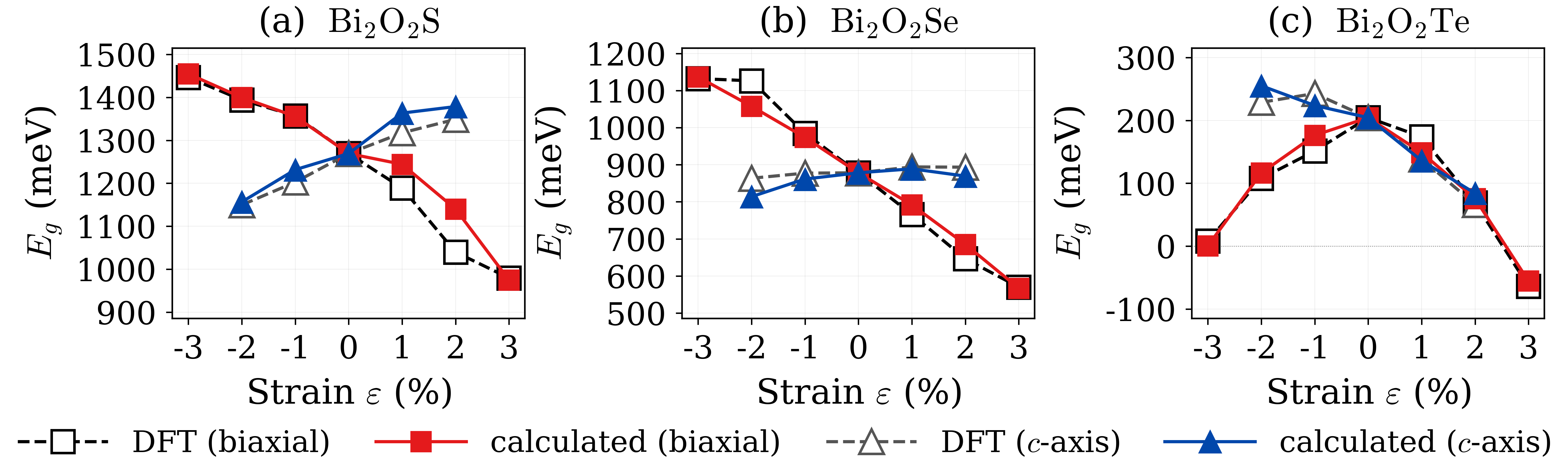}
  \caption{\textbf{Strain-dependent band-edge separations and calibrated descriptor-model predictions.} Comparison of mBJ+SOC DFT reference results and calibrated predictions under biaxial in-plane and uniaxial $c$-axis strain for (a)~$\Bis$, (b)~$\Bise$, and (c)~$\Bite$. Black dashed lines with open square markers represent the DFT results under biaxial strain, while red solid lines with filled square markers show the corresponding calibrated predictions. Similarly, gray dashed lines with open triangle markers represent the DFT results under $c$-axis strain, while blue solid lines with filled triangle markers show the corresponding calibrated predictions. The same compound-specific calibration coefficients are used for both deformation modes. Equilibrium values are reproduced by construction. Negative signed band-edge separations indicate overlap between the identified conduction and valence manifolds rather than a negative fundamental gap.}
  \label{fig:gap_biax_caxis}
\end{figure*}

Figure~\ref{fig:gap_biax_caxis} compares the calibrated descriptor-model predictions with the DFT gaps for both deformation modes. The predicted curves reproduce the principal material-dependent trends, including the monotonic biaxial gap reduction in $\Bis$ and $\Bise$ and the nonmonotonic response of $\Bite$. The use of a single coefficient set per compound for both strain modes is important: the model accommodates the two types of structural deformation without separate strain-mode-specific regressions. On the six held-out biaxial structures ($\varepsilon=\pm2\%$ across the three compounds), the model achieves an overall band-gap mean absolute error (MAE) of 38~meV, with a maximum absolute error of 100~meV. On the six held-out $c$-axis structures ($\varepsilon_c=\pm1\%$), the corresponding MAE is 20~meV, with a maximum error of 46~meV (Table~\ref{tab:accuracy}). These errors quantify the model's within-compound interpolation performance at strain magnitudes not included in the band-edge calibration. The material-resolved errors provide additional insight into the limitations of this accuracy. For held-out biaxial strain, the gap MAEs are 53, 54, and 8~meV for $\Bis$, $\Bise$, and $\Bite$, respectively. Under held-out $c$-axis strain, the corresponding errors are 37, 11, and 11~meV. Thus, the overall accuracy is not uniform across the family or strain directions: the biaxial response of $\Bite$ is represented particularly closely, whereas the largest deviations occur for $\Bis$ and $\Bise$ under biaxial deformation.

\begin{table*} [tp]
\caption{\textbf{Held-out band-edge prediction errors under biaxial and uniaxial strain.} Mean absolute errors (MAEs) for the conduction-band minimum (CBM), valence-band maximum (VBM), and band-edge separation, together with the maximum absolute gap error (MAX), in meV. The held-out configurations comprise biaxial strains of $\pm2\%$ and $c$-axis strains of $\pm1\%$ for each compound, giving six structures per deformation mode. These configurations were excluded from band-edge calibration but were included in the preceding Stage-2 SK-TB fitting.}
\label{tab:accuracy}
\begin{ruledtabular}
\begin{tabular}{lccccccccc}
 & \multicolumn{4}{c}{Biaxial} & & \multicolumn{4}{c}{Uniaxial ($c$-axis)} \\
 \cline{2-5} \cline{7-10}
 & CBM MAE & VBM MAE & Gap MAE & Gap MAX & & CBM MAE & VBM MAE & Gap MAE & Gap MAX \\
\hline
$\Bis$  & 31 & 43 & 53 & 100 & & 41 & 33 & 37 & 46 \\
$\Bise$ & 29 & 25 & 54 & 69 & & 43 & 53 & 11 & 16 \\
$\Bite$ & 3 &  4 & 8 & 9 & &  8 &  3 &  11 &  19 \\
All     & 21 & 24 & 38 & 100 & & 31 & 32 & 20 & 46 \\
\end{tabular}
\end{ruledtabular}
\end{table*}

\begin{figure*}[tp]
  \centering
  \includegraphics[width=\linewidth]{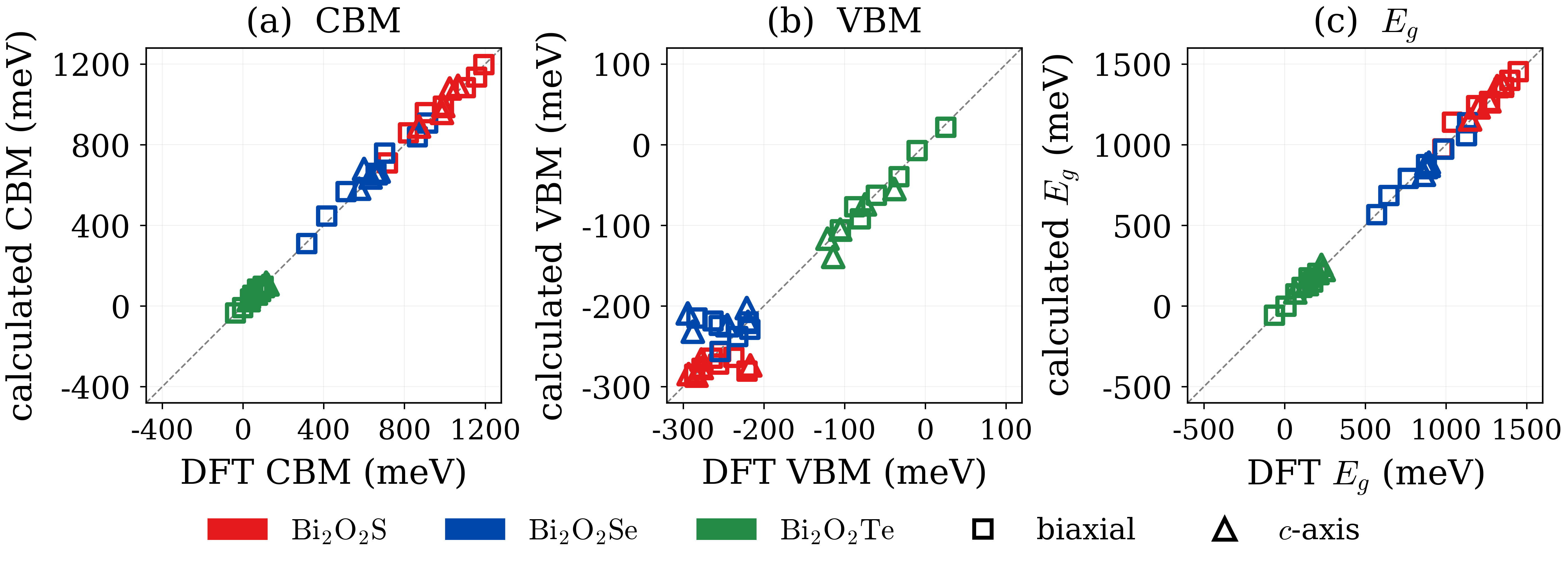} \caption{\textbf{Agreement between calibrated band-edge predictions and DFT reference values.} Comparison of calibrated descriptor-model predictions with mBJ+SOC DFT results for (a)~CBM energies, (b)~VBM energies, and (c)~signed band-edge separations under biaxial and uniaxial $c$-axis strain for $\Bis$ (red), $\Bise$ (blue), and $\Bite$ (green). Open square markers represent biaxial strain, while open triangle markers represent uniaxial $c$-axis strain. The diagonal indicates exact agreement. The dataset includes both calibration and held-out configurations; therefore, the plots illustrate overall agreement rather than exclusively held-out prediction. Band-edge energies are referenced to the Fermi energy of each corresponding configuration.}
  \label{fig:scatter}
\end{figure*}

The strain-resolved prediction errors are presented in Supplementary Fig.~S1. The largest held-out gap error is 100~meV for $\Bis$ at $+2\%$ biaxial strain, where the calibrated model overestimates the DFT gap. The material-dependent errors indicate that the calibration captures the principal strain trends without reproducing every response with equal accuracy. The accuracy of the individual band edges is examined in Fig.~\ref{fig:scatter}, which compares the predicted CBM and VBM energies, as well as their resulting band-edge separations, with DFT values. This comparison is important because errors in the individual band edges may partially cancel when their difference is evaluated. Table~\ref{tab:accuracy} therefore reports the CBM and VBM errors separately from the gap errors. The near-gap-closing regime of $\Bite$ provides a particularly sensitive example. At $-3\%$ biaxial compression, the DFT band-edge separation is approximately 8~meV, whereas the calibrated model predicts nearly coincident band edges. At $+3\%$ tension, the DFT and calibrated signed separations are approximately $-64$ and $-55$~meV, respectively. The model therefore reproduces the near-closure and band-overlap trends within the sampled strain range. Both $\pm3\%$ structures, however, were included in calibration; their agreement demonstrates fitted-range consistency rather than held-out prediction. The reduced descriptors also do not independently establish orbital inversion or topological character.

Finally, the calibration-strategy comparison in Supplementary Table~S14 illustrates the importance of representing both deformation modes when constructing the band-edge mapping. A calibration based only on biaxial deformation exhibits substantially larger errors under $c$-axis strain for $\Bis$ and $\Bise$ than the calibration incorporating both biaxial and out-of-plane structures. This behavior is consistent with the distinct changes in orbital-energy alignment and hopping geometry induced by the two deformation modes. The reduced descriptor framework therefore benefits from calibration structures that sample the relevant types of structural perturbation, rather than relying exclusively on a single deformation path. Within the investigated material family and strain range, the calibrated model reproduces the principal electronic trends and provides useful interpolation accuracy. Its performance under extrapolation, structural transformations, and changes in band-edge orbital character remains to be established.

\subsection{Design principles for analytical band-edge energy descriptors}
\label{subsec:descriptor_design_principles}

The preceding analysis suggests principles for constructing analytical band-edge descriptors, although the specific expressions developed for Bi$_2$O$_2$Ch are not necessarily transferable to other materials. A central insight is that the importance of an orbital interaction cannot be inferred from its hopping magnitude alone; its contribution also depends on orbital-energy alignment, bonding geometry, and momentum-dependent interference. In Bi$_2$O$_2$Ch, the axial descriptors at $\Gamma$ and $M$ incorporate different symmetry-weighted Bi--Ch hopping combinations, while the in-plane descriptor at $X$ uses a phenomenological effective coupling. This contrast illustrates why descriptor selection should account for both the orbital character of the relevant electronic states and the wave-vector dependence of their coupling. The objective is to retain the microscopic sensitivities relevant to band-edge evolution rather than reproduce the entire electronic spectrum.

The chemical evolution from S to Se to Te illustrates the importance of considering orbital-energy alignment alongside hopping information. Across the series, the selected momentum-dependent structure-factor magnitudes vary nonmonotonically, whereas the renormalized orbital-energy centers exhibit systematic shifts within the effective Hamiltonian representation. For the axial p$_z$ channel at $M$, the structure factor $\mathbb{S}^M=\sqrt{2}V_{pp\sigma}^{\mathrm{Bi-Ch}}(L_3)$ has magnitudes of approximately $0.34$, $0.19$, and $0.31$~eV for $\Bis$, $\Bise$, and $\Bite$, respectively. In contrast, the renormalized axial energy center $\bar e_z$ shifts systematically from $-4.16$ to $-3.51$ to $-1.30$~eV. These trends show that the chemical evolution cannot be understood simply as a monotonic weakening of Bi--Ch hopping. The orbital-energy centers, Bi--Ch energy detunings, and momentum-dependent structure factors must instead be considered together, although their individual contributions cannot be uniquely isolated from these trends alone. Because the band-edge mapping is calibrated separately for each compound, these comparisons provide physical insight into the descriptor evolution rather than demonstrating cross-compound prediction with a universal set of coefficients.

For researchers seeking to develop a reduced descriptor model for a new material family, the first task is to identify the electronic states controlling the target property, including their orbital character, reciprocal-space locations, and nearby competing extrema. An appropriate localized-orbital Hamiltonian can then be used to determine the relevant orbital-energy separations, hopping pathways, and their dependence on bonding geometry. Candidate descriptors can then be selected based on orbital symmetry, momentum-dependent interference, and sensitivity to structural changes. The reduced representation should retain the relevant orbital channels while accounting, where necessary, for interactions with eliminated states. In Bi$_2$O$_2$Ch, oxygen-mediated corrections to the selected Bi and Ch orbital energies and symmetry-informed combinations of Bi--Ch hoppings provide the basis for this reduction. The resulting descriptors also need not coincide with eigenvalues of the full Hamiltonian to provide useful information. For example, the selected axial energy descriptor \(E_M\) characterizes a particular p$_z$-derived orbital channel rather than the actual DFT conduction-band energy at \(M\), while the effective coupling \(\mathbb S_{\mathrm{eff}}^X\) used to construct the in-plane energy descriptor \(E_X\) is phenomenological rather than an exact Bloch sum of the selected orbital interactions. The physical meaning, approximations, and relevant structural sensitivities of each candidate descriptor should therefore be established before it is used for quantitative prediction.

Once the relevant descriptors have been constructed, the next task is to relate them quantitatively to the target band-edge energies through calibration. In the present framework, the analytical energy descriptors \(E_\Gamma\), \(E_M\), and \(E_X\), together with the in-plane orbital-energy center \(\bar e_{xy}\), provide the inputs to the calibrated band-edge expressions. The compound-specific coefficients \(n_i\) and \(m_i\), in contrast, are fitted to the DFT reference band edges to account empirically for contributions not fully resolved by the reduced model. Consequently, the fitted coefficients should not be interpreted as unique microscopic measures of individual bonding mechanisms. Calibration structures should also represent the types of perturbations for which the model will be used; the contrasting biaxial and $c$-axis responses examined here demonstrate the value of representing more than one deformation mode. Because the coefficients are calibrated to mBJ+SOC DFT, using a different electronic-structure reference would require reassessing the descriptors and recalibrating the model. Finally, validation should be defined relative to the entire modeling workflow, distinguishing configurations excluded from the final calibration from those excluded from the underlying microscopic model development. 

Once a reduced model has been calibrated, researchers can also use it to estimate band-edge changes under new structural conditions without repeating DFT calculations for every configuration. The procedure involves: (i) specifying the material and its crystal structure, including the relevant atomic positions; (ii) calculating the analytical descriptors \(E_\Gamma\), \(E_M\), \(E_X\), and \(\bar e_{xy}\) from the existing fitted model; and (iii) using the compound-specific calibration coefficients \(n_i\) and \(m_i\) to obtain the predicted CBM, VBM, and band-edge separation. For the Bi$_2$O$_2$Ch compounds studied here, this workflow could support the interpretation of strain-dependent measurements or the screening of candidate deformation conditions. The predictions remain limited to the investigated material and structural ranges, while determining changes in the reciprocal-space locations of the band extrema requires additional analysis.

Together, these two applications illustrate how physically informed descriptors can support both microscopic understanding and practical prediction of electronic responses. The applicability of either approach, however, depends on the material's bonding topology, symmetry, and electronic structure. Changes in band-edge orbital character, strong coupling to omitted states, or structural transformations may require additional orbital channels or a revised descriptor representation. Extension to other structures or material families therefore requires reassessing the relevant orbital interactions and, when necessary, reconstructing and recalibrating the model. The broader contribution is therefore not a universal band-edge formula, but a physically motivated strategy for constructing and applying compact, interpretable descriptors with clearly defined predictive limits.

\section{Conclusions}
\label{sec:conclusions}

We have developed a theoretical framework that connects microscopic orbital interactions to analytical descriptors of band-edge energies in layered Bi$_2$O$_2$Ch (Ch = S, Se, Te). By combining mBJ+SOC DFT, orbital analysis, and a fitted spinor Slater--Koster tight-binding model, we identify how orbital-energy alignment, oxygen-mediated hybridization, and momentum-dependent Bi--Ch hopping shape the electronic structure across the chalcogen series. The DFT results reveal progressive band-gap narrowing from S to Te, accompanied by changes in the valence-edge orbital character and a shift in the character and momentum-space location of the lowest conduction state in Bi$_2$O$_2$Te.

The main advance is a reduced analytical representation that preserves selected microscopic interactions relevant to band-edge evolution. Guided by the DFT band structures and orbital character, we focus on the axial channels at $\Gamma$ and $M$ and the in-plane channel at $X$, which capture selected electronic states relevant to the band-edge evolution across the three compounds. Selected-channel oxygen-mediated corrections and symmetry-informed Bi--Ch hopping combinations then yield three analytical energy descriptors, $E_\Gamma$, $E_M$, and $E_X$, together with the in-plane orbital-energy center $\bar e_{xy}$. These descriptors distinguish the effects of orbital-energy shifts, bond geometry, and momentum-dependent hopping, including Bloch-phase interference at $\Gamma$ and $M$. The $X$-point descriptor incorporates selected in-plane hopping information through a phenomenological approximation. Although these descriptors do not directly represent the DFT band extrema, they provide physically motivated inputs for calibrated band-edge prediction.

After compound-specific calibration, the framework predicts band gaps for configurations excluded from band-edge calibration, with mean absolute errors of 38~meV under biaxial strain and 20~meV under $c$-axis strain. It also reproduces the near-gap-closing and band-overlap trends of strained Bi$_2$O$_2$Te within the sampled calibration range. These results establish the accuracy of the calibrated band-edge mapping within the investigated strain range, rather than independent prediction for structures excluded from the underlying SK-TB fitting.

More broadly, this work demonstrates a route from detailed electronic-structure calculations to compact, interpretable models that retain selected microscopic information and support quantitative band-edge prediction. Although the present descriptors and calibration coefficients are material-specific, the strategy of combining orbital analysis, symmetry-informed reduction, and calibration can guide the construction of analogous models for other materials. The resulting framework provides a basis for both interpreting band-edge changes and efficiently evaluating structural perturbations within its calibrated regime.

\section{Methods}

\subsection{Crystal structure description}
\label{sec:crystal}

\begin{figure}
    \centering
\includegraphics[width=\linewidth]{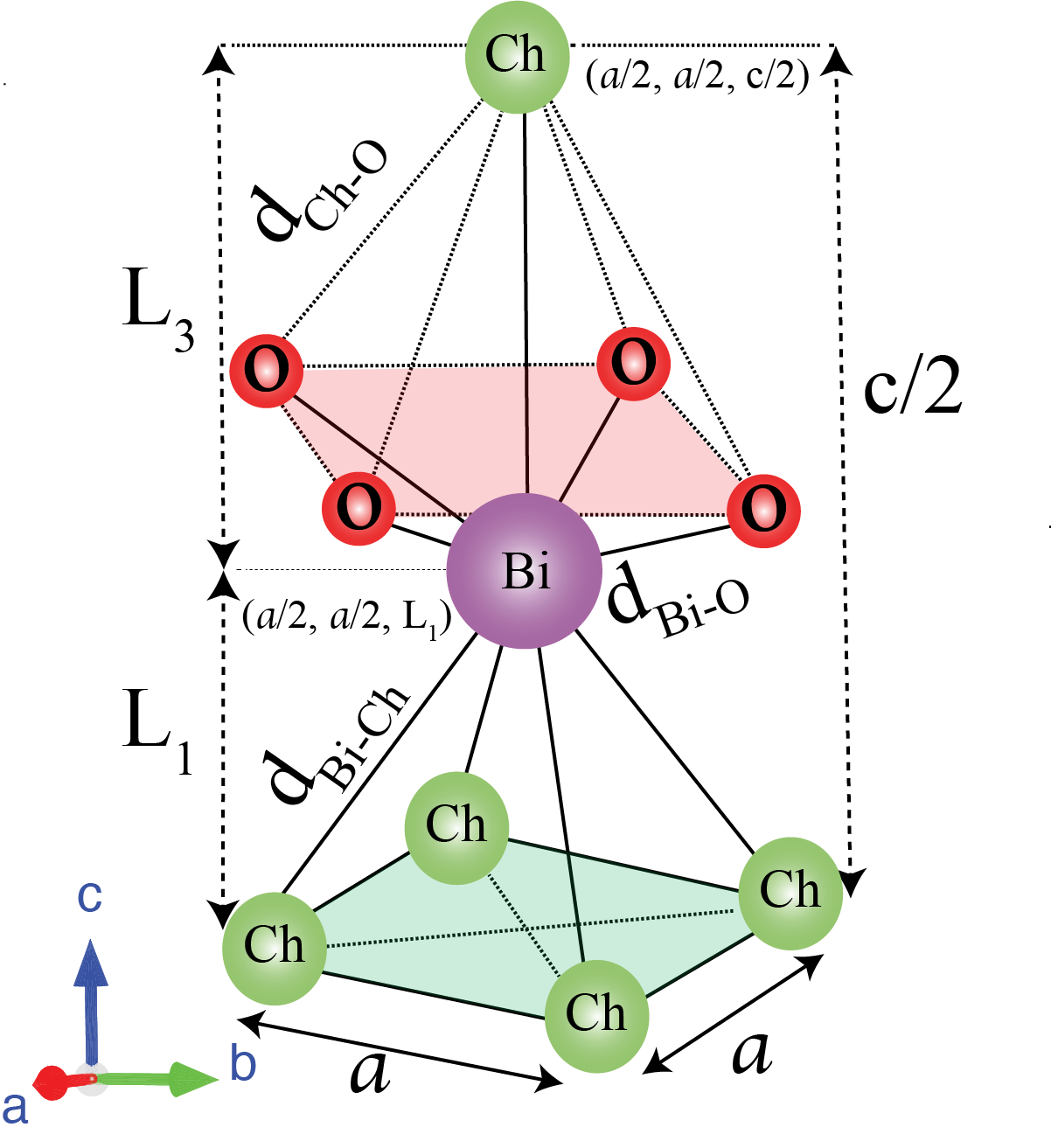}
   \caption{{\bf Local coordination environment of Bi in Bi$_2$O$_2$Ch.}
    Schematic showing the local coordination and structural quantities used in the electronic-structure analysis. The central Bi atom is coordinated to four laterally displaced Ch neighbors with Bi--Ch bond length \(d_{\mathrm{Bi-Ch}}\) and vertical separation \(L_1\), and to four O neighbors with Bi--O bond length \(d_{\mathrm{Bi-O}}\). An additional Ch neighbor lies along the crystallographic \(c\) direction with axial Bi--Ch separation \(L_3\); its bonds to the four O atoms, of length \(d_{\mathrm{Ch-O}}\), are shown with dotted lines. The four tilted Ch neighbors are periodic images of the Ch site at \((0,0,0)\), while the axial neighbor is located at \((a/2,a/2,c/2)\). The \((a,b,c)\) triad denotes the crystallographic axes.}
    \label{fig:local_coordination}
\end{figure}

Bi$_2$O$_2$Ch (Ch = S, Se, Te) are layered bismuth oxychalcogenides composed of alternating [Bi$_2$O$_2$]$^{2+}$ and Ch$^{2-}$ layers, with Bi--O--Bi oxide slabs separated by Ch layers along the crystallographic \(c\) direction~\cite{Luan2025,article} (Table~\ref{tab:crystal_properties}). The tetragonal reference structures of the three compounds are illustrated in Supplementary Table~S1, and their lattice parameters are summarized in Table~\ref{tab:crystal_properties}. This layered arrangement produces distinct Bi--O and Bi--Ch bonding environments relevant to the band-edge electronic structure~\cite{DING20224274}. Figure~\ref{fig:local_coordination} illustrates the local Bi coordination and defines the corresponding structural quantities used throughout the analysis. The conventional unit cell contains two Ch, four O, and four Bi atoms occupying the \(2a\), \(4d\), and \(4e\) Wyckoff positions, respectively. In the local coordinate convention of Fig.~\ref{fig:local_coordination}, one of the symmetry-equivalent Bi positions is written as \((1/2,1/2,z_\mathrm{Bi})\), with \(z_\mathrm{Bi}\) measured relative to the nearest Ch layer. We characterize the local geometry using four geometric quantities: the in-plane lattice constant $a$, the out-of-plane lattice constant $c$, the Bi height $L_1 = z_\mathrm{Bi}c$ measured from the nearest Ch layer, and the axial Bi--Ch separation $L_3 = c/2 - L_1$. As illustrated in Fig.~\ref{fig:local_coordination}, the four laterally displaced nearest-neighbor Ch atoms form tilted Bi--Ch bonds of length
\begin{equation}
  d_\mathrm{Bi-Ch} = \sqrt{\tfrac{a^2}{2} + L_1^2},
\end{equation}
while the axial Bi--Ch bond lies along the crystallographic $c$ direction and has length $L_3$. Thus, the layered crystal structure produces geometrically distinct tilted and axial Bi--Ch coordination environments.  

\begin{table}
\caption{{\bf Lattice parameters of the tetragonal reference structures.}
The in-plane ($a$) and out-of-plane ($c$) PBE-relaxed lattice constants of Bi$_2$O$_2$Ch (Ch = S, Se, Te) in the common tetragonal $I4/mmm$ (No.~139) reference structure used in this work.}
\label{tab:crystal_properties}
\centering
\setlength{\tabcolsep}{6pt}
\renewcommand{\arraystretch}{1.6}
\begin{tabular}{lccc}
\hline
Compound & Space Group & $a$ (\AA) & $c$ (\AA) \\
\hline
Bi$_2$O$_2$S & $I4/mmm$ & $3.86$ & $12.13$\\
\hline
Bi$_2$O$_2$Se & $I4/mmm$ & $3.92$ & $12.37$\\
\hline
Bi$_2$O$_2$Te & $I4/mmm$ & $4.02$ & $12.86$ \\
\hline
\end{tabular}
\end{table}

All three compounds were modeled using a common tetragonal $I4/mmm$ reference structure (Table~\ref{tab:crystal_properties}) to enable consistent comparisons of their band-edge properties and SK-TB parameters. Bi$_2$O$_2$Se and Bi$_2$O$_2$Te are commonly described by the tetragonal \(I4/mmm\) structure~\cite{Wang2018,Eremeev2019,Liu2024}, whereas Bi$_2$O$_2$S has been reported to adopt a slightly distorted orthorhombic structure, designated \(Pnnm\) (No.~58) in the standard setting~\cite{Bi2o2s} or \(Pnmn\) in an alternative crystallographic setting~\cite{PACQUETTE201427,Eremeev2019}. The lower-symmetry structure of Bi$_2$O$_2$S has been attributed to the stereochemical activity of the Bi \(6s^2\) lone pair, which promotes Bi off-centering and associated lattice distortion~\cite{bu2020lonepair}. Our calculations therefore compare chalcogen substitution within the common tetragonal reference, allowing lattice parameters and internal coordinates to vary while retaining the same symmetry. The resulting trends should not be interpreted as a comparison of the equilibrium ground-state polymorphs.

\subsection{Density functional theory reference calculations}
\label{sec:dft}

We performed DFT calculations using the Vienna Ab initio Simulation Package (VASP, version 6.4.2)~\cite{Kresse1996}. Structural relaxations were performed using the projector-augmented-wave (PAW) method~\cite{Paw} with the Perdew--Burke--Ernzerhof generalized-gradient approximation (PBE-GGA) exchange-correlation functional~\cite{PhysRevLett.77.3865}. We used a plane-wave cutoff of 550~eV and tested \(k\)-point convergence at the PBE level without spin--orbit coupling (SOC) using Monkhorst--Pack meshes ranging from \(3\times3\times3\) to \(13\times13\times13\). Convergence tests of the total energy and band-edge positions indicated that an \(8\times8\times8\) mesh was sufficient, with changes below 0.2 meV/atom in total energy and 1 meV in band-edge positions relative to the \(13\times13\times13\) mesh. The \(8\times8\times8\) mesh was used for production calculations. We used an electronic energy convergence threshold of $10^{-8}$~eV and a force convergence criterion of $2\times10^{-2}$~eV \AA$^{-1}$ for structural relaxation.

The equilibrium Bi$_2$O$_2$Ch structures were relaxed using PBE without SOC within the common tetragonal \(I4/mmm\) reference structure described in the previous subsection. These optimized geometries were used as the equilibrium references \((\varepsilon=0)\) for the strain calculations. To investigate the strain-dependent electronic structure, we considered both in-plane biaxial and out-of-plane uniaxial strain. In-plane biaxial strain was applied by varying \(a\) and \(b\) equally from \(-3\%\) to \(+3\%\) relative to their equilibrium values in 1\% increments while keeping \(c\) fixed at its equilibrium value. Uniaxial \(c\)-axis strain was applied by varying \(c\) from \(-2\%\) to \(+2\%\) in 1\% increments while keeping \(a\) and \(b\) fixed at their equilibrium values. For each nonzero strain configuration, the prescribed lattice parameters were held fixed during structural relaxation, while the internal atomic coordinates were optimized using PBE+SOC. 

The electronic structures of the equilibrium and strained configurations were subsequently calculated using the Tran--Blaha modified Becke--Johnson (TB-mBJ, hereafter mBJ) exchange potential~\cite{Kurth2005,tran2009} together with SOC. This approach generally improves semiconductor band-gap predictions relative to PBE while remaining computationally less expensive than hybrid-functional or \(GW\) calculations, and has previously been applied to bismuth oxychalcogenides~\cite{Eremeev2019,Wang2018}. The resulting mBJ+SOC band structures and density of states (DOS) provided the reference electronic-structure data for SK-TB parameter fitting and subsequent band-edge analysis. 

\subsection{Slater--Koster tight-binding Hamiltonian}
\label{subsec:tb}

To obtain a physically interpretable description of the electronic structure, we construct a Slater--Koster~\cite{Slater1928, SlaKoNet} tight-binding (SK-TB) model~\cite{Lima2022, Wang2021} on a p-only spinor basis consisting of Bi 6p, O 2p, and Ch np orbitals with spin--orbit coupling (SOC). Each atomic site contributes the six spin-orbitals \{p$_x$, p$_y$, p$_z$\} $\otimes$ \{$\uparrow$, $\downarrow$\}. With four Bi, four O, and two Ch atoms in the conventional unit cell, the resulting Hamiltonian has 60 spinor basis states and, therefore, 60 SK-TB bands. We express each Bloch eigenstate in this atomic orbital basis as
\begin{equation}
\ket{\psi_{n\mathbf{k}}} = \frac{1}{\sqrt{N_c}}\sum_{i=1}^{N_c} e^{i\mathbf{k}\cdot\mathbf{R}_i} \sum_{\alpha a}\sum_{\mu s}c^n_{\alpha a \mu s}(\mathbf{k}) \ket{\mathbf{R}_i + \mathbf{\tau}_{\alpha a}; \text{p}_\mu^{\alpha}, s}.
\label{eq:sktb_bloch_expansion}
\end{equation}
Here, $N_c$ is the number of unit cells, \(\mathbf{R}_i\) is the lattice vector of the \(i\)th unit cell, \(\alpha \in \{ \text{Bi, O, Ch} \}\) and $a$ identify the atomic species and site, $\mathbf{\tau}_{\alpha a}$ denotes the atomic position within the unit cell. The index \(\mu \in \{x,y,z\}\) labels the p orbital, \(s \in \{\uparrow, \downarrow\}\) labels spin, and \(c^n_{\alpha a \mu s}(\mathbf{k})\) is the expansion coefficient corresponding to orbital p$_\mu^\alpha$ with spin $s$ on atom $a$ of species $\alpha$ in band $n$. Bloch symmetry reduces the problem at each $\mathbf{k}$ point to a $60\times60$ Hamiltonian represented in the basis of one conventional unit cell. Projecting the tight-binding Hamiltonian onto this Bloch basis defines $H(\mathbf{k})$. In the orthogonal SK-TB basis, the overlap matrix is \(S(\mathbf{k})=I\), and the energy bands are obtained by solving 
\begin{equation}
  H(\mathbf{k})\ket{\psi_{n\mathbf{k}}}
    = E_n(\mathbf{k})\ket{\psi_{n\mathbf{k}}}.
\end{equation}
We decompose the Hamiltonian as
\begin{equation}
  H(\mathbf{k}) = H_\mathrm{onsite} + H_\mathrm{hop}(\mathbf{k}) +  H_\mathrm{SOC}.
\end{equation}
The onsite term assigns a species-dependent energy \(\varepsilon_\text{p}^X\) to the three p orbitals of each species \(X\in\{\mathrm{Bi,O,Ch}\}\), without introducing an explicit onsite crystal-field splitting. The hopping term is constructed using the two-center SK approximation~\cite{Slater1928,Menezes2017,Sink2021}. For hopping from atom $\alpha a$ in a reference unit cell to atom $\beta b$ in a cell displaced by lattice vector $\mathbf{R}$, the bond vector is $\mathbf{r}=\mathbf{R}+\mathbf{\tau}_{\beta b}-\mathbf{\tau}_{\alpha a}$. We use this vector to determine the bond length and direction cosines entering the SK hopping integrals, while the corresponding Bloch Hamiltonian element carries the phase factor $e^{i\mathbf{k}\cdot\mathbf{R}}$, consistent with Eq.~\ref{eq:sktb_bloch_expansion}. For a bond of pair type \(q\) connecting orbitals p\(_\mu\) and p\(_\nu\), the hopping matrix element is
\begin{equation}
   t^{(q)}_{\mu \nu}(\mathbf{r})=l_\mu l_\nu V^{(q)}_{\text{pp}\sigma}(r) + (\delta_{\mu \nu} - l_\mu l_\nu ) V^{(q)}_{\text{pp}\pi}(r), \quad r = |\mathbf{r}|.
\label{eq:sk_hopping_matrix_element}
\end{equation}
Here, \(l_\mu=\mathbf{r}\cdot \hat{\mu}/r\) is the direction cosine along Cartesian direction $\mu$, $\delta_{\mu \nu}$ is the Kronecker delta, and $V^{(q)}_{\text{pp}\sigma}(r)$ and $V^{(q)}_{\text{pp}\pi}(r)$ are the radial $\sigma$- and $\pi$-type p--p hopping integrals. Equation~\ref{eq:sk_hopping_matrix_element} specifies the \(3\times3\) orbital hopping block for each bond. We evaluate this block for six atomic pair types: Bi--Bi, Bi--O, Bi--Ch, O--O, O--Ch, and Ch--Ch. All corresponding bonds across periodic images satisfying \(R_{\min}\le r<R_{\mathrm{cut}}\) are included without an additional neighbor-shell truncation. We represent the radial hopping integrals by Chebyshev polynomial expansions~\cite{WANG2025100039,CHEBDFTB}, allowing their distance dependence to be fitted rather than fixed to a prescribed analytical form. We map the bond distance $r \in [R_\mathrm{min}, R_\mathrm{cut}] = [1.5, 10]$~\AA ~to $x \in [-1,1]$ via \begin{equation}
    x(r) = 2\frac{(r - R_\mathrm{min})}{(R_\mathrm{cut} - R_\mathrm{min})} - 1.
\end{equation}
We then expand each SK integral as
\begin{equation}
  V_{pp\xi}^{(q)}(r) = \sum_{n=0}^{N_\mathrm{cheb}-1}
  C_{q,\xi,n}\;\underbrace{T_n[x(r)]\cdot
  \tfrac{1}{2}[\cos(\pi r/R_\mathrm{cut})+1]}_{\phi_n(r)},
  \label{eq:cheb_sk}
\end{equation}
where $T_n$ is the Chebyshev polynomial of order $n$ of the first kind~\cite{Mason2003,Rivlin1990},\(C_{q,\xi,n}\) is a fitted coefficient, and $N_{\text{cheb}}$ is the number of Chebyshev basis functions ($N_{\text{cheb}} = 10$). The raised-cosine envelope makes the hopping functions approach zero smoothly at \(R_{\mathrm{cut}}\); hopping is set to zero beyond this cutoff. The functions are evaluated at the bond lengths of each equilibrium or strained structure. The final fitted radial hopping functions are specified by the Chebyshev coefficients reported in Supplementary Tables~S6, S7 and S8. 

In the spinor Hamiltonian, the hopping terms are spin conserving, with identical blocks for the spin-up and spin-down sectors. Spin mixing arises from SOC, which is included as an onsite atomic term. For an atom of chemical species \(X\), the local SOC contribution is given by
\begin{equation}
H^{(X)}_\mathrm{SOC} = \lambda_X \mathbf{L}\cdot\mathbf{S},
\label{eq:hamiltonian_SOC}
\end{equation}
where $\lambda_X$ is the species-dependent SOC constant~\cite{Winkler2003}. The total \(H_{\mathrm{SOC}}\) Hamiltonian is constructed by placing the corresponding local SOC block on each atomic site. In the basis
$\{\text{p}_x\!\uparrow, \text{p}_y\!\uparrow, \text{p}_z\!\uparrow,
\text{p}_x\!\downarrow, \text{p}_y\!\downarrow, \text{p}_z\!\downarrow\}$, the local SOC block for a species with SOC constant \(\lambda\) is
\begin{equation}
  H_\mathrm{SOC}(\lambda) = \frac{\lambda}{2}
  \begin{pmatrix}
  0     & -i    & 0     & 0     & 0     & 1     \\[2pt]
  i     & 0     & 0     & 0     & 0     & -i    \\[2pt]
  0     & 0     & 0     & -1    & i     & 0     \\[2pt]
  0     & 0     & -1    & 0     & i     & 0     \\[2pt]
  0     & 0     & -i    & -i    & 0     & 0     \\[2pt]
  1     & i     & 0     & 0     & 0     & 0
  \end{pmatrix}.
  \label{eq:soc_matrix}
\end{equation}
For a given species, this Hermitian matrix has four eigenstates with energy $+\lambda/2$, corresponding to the $j = 3/2$ manifold, and two eigenstates with energy $-\lambda$, corresponding to the $j = 1/2$ manifold. The resulting atomic p-level splitting is $\Delta E_\mathrm{SOC} = \frac{3}{2}\lambda$. 

\subsection{SK-TB parameter fitting}

We obtain the SK-TB parameters by minimizing the difference between the SK-TB and mBJ+SOC DFT band energies along the high-symmetry path shown in Fig.~\ref{fig:sktb_dft_comparison}, using \(N_k=140\) \(k\) points and \(N_b=60\) bands. The DFT fitting window contains the 36 highest occupied bands and the 24 lowest unoccupied bands (indices 21–80, with 56 occupied bands in the DFT calculations). At each \(k\) point, these bands are matched by energy ordering to the 36 occupied and 24 unoccupied SK-TB bands, without orbital-character-based matching. For each compound, the fitted parameters consist of three p-orbital onsite energies ($\varepsilon_\text{p}^\text{Bi}$, $\varepsilon_\text{p}^\text{Ch}$, $\varepsilon_\text{p}^\text{O}$); three SOC constants (\(\lambda_\text{Bi}\), \(\lambda_\text{Ch}\), and \(\lambda_\text{O}\)); and the Chebyshev coefficients defining the hopping functions \(V^{(q)}_{\text{pp}\sigma}(r)\) and \(V^{(q)}_{\text{pp}\pi}(r)\) for the six pair types. We optimize the parameters in two stages using AdamW~\cite{Loshchilov2019}, with automatic differentiation through the Hamiltonian eigensolver. Stage 1 fits the equilibrium bands from a single preliminary parameter set. Stage 2 starts from the optimized Stage-1 parameters and incorporates the equilibrium structure and eight strained configurations (biaxial and \(c\)-axis strains of \(\pm1\%\) and \(\pm2\%)\), selecting one strained configuration per iteration. Both stages use the same band window and \(k\)-point path. Optimization settings and initial parameter values are summarized in Supplementary Tables~S3 and~S4, respectively.

To compare band energies during optimization, the SK-TB and DFT band energies were aligned at their respective valence-band maxima. For configuration \(t\), the alignment shift and residual are
\begin{align}
s_t &=\max_k E^{\mathrm{DFT},t}_{k,\mathrm{VB}}-\max_k E^{\mathrm{TB},t}_{k,\mathrm{VB}}, \quad{\text{and}} \nonumber \\ 
\Delta^{(t)}_{kj} &=E^{\mathrm{TB},t}_{kj}+s_t-E^{\mathrm{DFT},t}_{kj}.
\label{eq:fit_vbm_alignment}
\end{align}
Here, VB denotes the highest occupied band. The VBM alignment was used during fitting, while midgap alignment is used for the final RMSE evaluation (Eq.~\eqref{eq:rmse}). The Stage-1 and Stage-2 objectives are 
\begin{align}
\mathcal L^{(1)}(\theta) &=\mathcal L_{\mathrm{eq}}(\theta), \quad{\text{and}}\\
\mathcal L^{(2)}(\theta;t) &=\mathcal L_{\mathrm{eq}}(\theta) +\mathcal L^{(t)}_{\mathrm{strain}}(\theta) +\mathcal R(\theta).
\label{eq:stage-objectives}
\end{align}
Here, \(\theta\) denotes the SK-TB fitting parameters and \(t\) indexes the strained configuration selected at a given Stage-2 iteration. Stage 2 additionally includes the strain-dependent loss and regularization term \(\mathcal R\). The equilibrium loss combines weighted band-energy errors, targeted band-edge errors, and a gap-protection penalty:
\begin{equation}
\mathcal L_{\mathrm{eq}}
= \sum_{k,j}W_{kj} \left[\Delta_{kj}^{(\mathrm{eq})}\right]^2 +\mathcal L_{\mathrm{edge}}
+\mathcal P.
\label{eq:leq_full}
\end{equation}
The band-energy weights are
\begin{equation}
W_{kj} =\frac{0.7w_j+0.3\kappa_k}{N_kN_b},
\end{equation}
where \(w_j=8\) for the two highest valence bands, \(w_j=12\) for the four lowest conduction bands, and \(w_j=1\) otherwise. The factor \(\kappa_k=2\) at \(k\)-points where the DFT direct gap falls below the median direct gap along the sampled path, and \(\kappa_k=1\) elsewhere. The band-edge loss targets the direct gap \(g_k\), the splitting \(s_k\) between the two lowest conduction bands, the valence-window span \(W_v\), and the indirect gap \(E_{\mathrm{ind}}\):
\begin{align}
\mathcal L_{\mathrm{edge}}
={}&6\left\langle(\Delta g_k)^2\right\rangle_k
+6\left\langle(\Delta s_k)^2\right\rangle_k\\
&+2(\Delta W_v)^2
+10(\Delta E_{\mathrm{ind}})^2.
\end{align}
Here, \(\Delta X=X^{\mathrm{TB}}-X^{\mathrm{DFT}}\), and
\begin{align}
g_k&=E_{c_1}(k)-E_{v_1}(k),\\
s_k&=E_{c_2}(k)-E_{c_1}(k),\\
W_v&=\left\langle
E_{v,\mathrm{low}}(k)-E_{v_1}(k)
\right\rangle_k,\\
E_{\mathrm{ind}}
&=\min_k E_{c_1}(k)-\max_k E_{v_1}(k).
\end{align}
Here, \(v_1\), \(c_1\), and \(c_2\) denote the highest valence and the two lowest conduction bands, respectively, and \(v,\mathrm{low}\) denotes the lowest valence band in the fitted window. The signed quantity \(W_v\) follows the fitting implementation. The notation \(\langle f_k\rangle_k=N_k^{-1}\sum_{k=1}^{N_k}f_k\) denotes averaging over the \(N_k=140\) sampled \(k\)-points; \(W_v\) and \(E_{\mathrm{ind}}\) are evaluated before their squared errors enter the loss. The weights were selected empirically to emphasize the electronic features relevant to the band-edge analysis. 

The gap-protection penalty, included in the equilibrium loss in both fitting stages (Eq.~\ref{eq:leq_full}), discourages excessively small direct gaps and negative indirect gaps in the equilibrium SK-TB band structure.
\begin{align}
\mathcal P=
100\left\langle
\left[g_{\min}-g_k^{\mathrm{TB}}\right]_+^2
\right\rangle_k
+
200\left[-E_{\mathrm{ind}}^{\mathrm{TB}}\right]_+^2,
\end{align}
Here, the reference threshold is \(g_{\min}=0.15E_g^{\mathrm{DFT}}\), where \(E_g^{\mathrm{DFT}}\) is the equilibrium mBJ+SOC indirect gap evaluated along the fitting \(k\)-point path, and \([x]_+=\max(x,0)\). The first term penalizes direct gaps below this threshold, while the second discourages a negative SK-TB indirect gap. Unlike \(\mathcal L_{\mathrm{edge}}\), this penalty does not target a specific gap magnitude; it discourages gap closure or inversion during optimization.

In addition to the equilibrium fitting loss, Stage 2 incorporates the electronic response to lattice deformation through a strain-dependent band-energy loss
\begin{equation}
\mathcal L_{\mathrm{strain}}^{(t)} = \frac{1}{N_kN_b} \sum_{k=1}^{N_k}\sum_{j=1}^{N_b} \left[\Delta_{kj}^{(t)}\right]^2.
\label{eq:lstrain}
\end{equation}
Here, \(t\) identifies the selected strained configuration, and the VBM-aligned residuals \(\Delta_{kj}^{(t)}\) are defined in Eq.~\ref{eq:fit_vbm_alignment}. This term constrains the response of the distance-dependent SK hopping functions to strain-induced changes in bond lengths and local geometry. Stage 2 also includes four soft regularizers:
\begin{equation}
\mathcal R= \mathcal R_{\mathrm{drift}} +\mathcal R_{\mathrm{sign}} +\mathcal R_{\mathrm{smooth}} +\mathcal R_{1/r^2},
\label{eq:fit_regularization}
\end{equation}
defined by
\begin{align}
\mathcal R_{\mathrm{drift}} &= 0.05\left\langle
(\varepsilon_X-\varepsilon_X^{(0)})^2 \right\rangle_X, \\[6pt]
\mathcal R_{\mathrm{sign}} &= 2\left\langle (C_{q,\sigma,0})_-^2+
(C_{q,\pi,0})_+^2 \right\rangle_q, \\[6pt]
\mathcal R_{\mathrm{smooth}} &= 5\times10^{-3} \sum_{n=0}^{N_{\mathrm{cheb}}-1} \left(\frac{n}{N_{\mathrm{cheb}}-1}\right)^2 \left\langle C_{q,\xi,n}^2\right\rangle_{q,\xi},
\\[6pt]
\mathcal R_{1/r^2} & = 0.3\left\langle
\left[V_{q,\xi}(ud_{\mathrm{nn}}^{(q)})
-u^{-2}\operatorname{sg} \left[V_{q,\xi}(d_{\mathrm{nn}}^{(q)})\right] \right]^2 \right\rangle_{q,\xi,u}.
\label{eq:R_terms}
\end{align}
Here, \(X\in\{\mathrm{Bi,O,Ch}\}\), \(q\) labels the six pair types, \(\xi\in\{\sigma,\pi\}\), and \(u\in\{0.9,1.1\}\). The brackets \(\langle\cdot\rangle_X\), \(\langle\cdot\rangle_q\), \(\langle\cdot\rangle_{q,\xi}\), and \(\langle\cdot\rangle_{q,\xi,u}\) denote arithmetic averages over the indices indicated in their subscripts, corresponding to 3, 6, 12, and 24 contributions, respectively. The sum over Chebyshev order \(n\) in \(\mathcal R_{\mathrm{smooth}}\) is performed separately. The quantity \(d_{\mathrm{nn}}^{(q)}\) denotes the nearest-neighbor distance for pair type \(q\), while \((x)_+=\max(x,0)\) and \((x)_-=\max(-x,0)\). The stop-gradient operator \(\operatorname{sg}[\cdot]\) evaluates its argument using the current coefficients but excludes its derivative.

The drift, sign, smoothness, and \(1/r^2\) terms constrain changes in onsite energies, signs of the leading hopping coefficients, higher-order Chebyshev coefficients, and deviations from Harrison-type scaling, respectively. These are soft regularizers with empirically selected weights. The coefficient 0.3 multiplying the average over \(u\) is equivalent to 0.15 multiplying the sum over its two values. The stop-gradient reference is updated at each iteration but excluded from the gradient calculation. Hard bounds were imposed only on the nonnegative SOC constants, with upper limits of 3.0 eV for Bi; 0.3 eV for O in Bi$_2$O$_2$S and Bi$_2$O$_2$Se and 0.5 eV for O in Bi$_2$O$_2$Te; and 0.8 eV for Ch in the S and Se compounds and 1.5 eV for Ch in the Te compound. Onsite energies and Chebyshev coefficients were unbounded. Each compound was fitted from a single initialization, without a multi-start test. The final fitted onsite energies and SOC constants are reported in Supplementary Table~S5, panels (a) and (c), while the complete Chebyshev coefficients are provided in Supplementary Table~S6,~S7 and~S8.

We evaluate the final fit quality using the unweighted root-mean-square error (RMSE),
\begin{equation}
\mathrm{RMSE} = \sqrt{ \frac{1}{N_kN_b} \sum_{k=1}^{N_k}\sum_{j=1}^{N_b} \left[ \widetilde E_{kj}^{\mathrm{TB}} -\widetilde E_{kj}^{\mathrm{DFT}}\right]^2 },
\label{eq:rmse}
\end{equation}
where the eigenvalues are aligned to their respective midgap energies:
\begin{equation}
\widetilde E_{kj}^{M} = E_{kj}^{M}-E_{\mathrm{mid}}^{M}, \qquad
E_{\mathrm{mid}}^{M} = \frac{E_{\mathrm{VBM}}^{M} +E_{\mathrm{CBM}}^{M}}{2},
\end{equation}
with \(M\in\{\mathrm{TB,DFT}\}\). Unlike the weighted, VBM-aligned optimization loss, the RMSE is evaluated after fitting using midgap-aligned equilibrium bands over the same 60 bands and 140 \(k\) points. The Stage-1 and Stage-2 RMSE values are compared in Supplementary Table~S9. The final Stage-2 parameters are used without further adjustment in the subsequent bonding, descriptor, and structure-factor analyses.

\subsection{L\"owdin reduction and effective band-edge Hamiltonian}
\label{sec:effective_hamiltonian}

The complete $60\times60$ spinor SK-TB Hamiltonian describes the electronic structure but does not isolate the interactions that govern the band extrema. The orbital-resolved electronic structures (Fig.~\ref{fig:band_dos_structures}) reveal substantial Bi and Ch contributions near the band edges, together with O-mediated hybridizations that vary between compounds. We therefore construct an approximate band-edge description in which selected Bi and Ch orbital energies and hopping interactions are retained explicitly, while O-mediated contributions are incorporated through an effective self-energy.

Our starting point is L\"owdin downfolding~\cite{Lowdin1951,Lowdin1962}, which is closely related to the Feshbach projection method~\cite{feshbach1958}. At a given Bloch wave vector $\mathbf{k}$, we partition the SK-TB basis into a retained subspace \(P\) containing the Bi and Ch orbitals and an eliminated subspace \(Q\) containing the O orbitals. For the conventional unit cell, these subspaces contain 36 and 24 spinor basis states, respectively. In block form,
\begin{equation}
H (\mathbf{k})=
\begin{pmatrix}
H_{PP}(\mathbf{k}) & H_{PQ}(\mathbf{k})\\
H_{QP}(\mathbf{k}) & H_{QQ}(\mathbf{k})
\end{pmatrix}.
\end{equation}
Here, \(H_{PP}(\mathbf{k})\) contains the Bi and Ch onsite energies, SOC, and direct Bi--Ch, Bi--Bi, and Ch--Ch hoppings; \(H_{QQ}(\mathbf{k})\) contains the corresponding O onsite, SOC, and O--O hopping terms; and \(H_{PQ}(\mathbf{k})=H_{QP}^{\dagger}(\mathbf{k})\) describes the Bi--O and Ch--O couplings. Eliminating the \(Q\) subspace gives the effective Hamiltonian
\begin{align}
H_{\mathrm{eff}}(E,\mathbf{k})
&= H_{PP}(\mathbf{k})+\boldsymbol{\Sigma}_{\mathrm Q}(E,\mathbf{k}), \quad \text{where}\\
\boldsymbol{\Sigma}_{\mathrm Q}(E,\mathbf{k})
&= H_{PQ}(\mathbf{k})
[E-H_{QQ}(\mathbf{k})]^{-1}H_{QP}(\mathbf{k}).
\label{eq:lowdin_general}
\end{align}
The term \(\mathbf{\Sigma}_{\mathrm Q}(E,\mathbf k)\) describes virtual transitions from the retained subspace \(P\) into the eliminated subspace \(Q\) and back. In the present system, \(Q\) consists of O orbitals, so we denote this contribution by \(\boldsymbol\Sigma_{\mathrm O}\equiv\boldsymbol\Sigma_Q\) hereafter. Provided that $[E-H_{QQ}(\mathbf{k})]$ is invertible, the Löwdin relation is exact, and the retained component \(|\psi_P\rangle\) of a full SK-TB eigenstate satisfies \(H_{\mathrm{eff}}(E,\mathbf{k})|\psi_P\rangle=E|\psi_P\rangle\). Rather than solving this energy-dependent eigenvalue problem, we retain selected channel-diagonal self-energy corrections and direct hopping contributions, followed by a further reduction of the 36-dimensional Bi--Ch subspace to representative orbital channels. The resulting analytical Hamiltonian is therefore an approximation to the full downfolded SK-TB Hamiltonian. We approximate the selected Bi--O self-energy corrections using second-order perturbation theory and treat Ch--O hybridization by diagonalizing a restricted local star Hamiltonian. The latter treatment is nonperturbative within the selected orbital-channel approximation and accommodates both weak and appreciable Ch--O coupling, but does not constitute an exact evaluation of the full L\"owdin self-energy. The reduced model omits three classes of contributions: O-mediated off-diagonal Bi--Ch coupling, O-mediated intersite self-energy couplings between distinct Bi sites or distinct Ch sites, and O--O hopping within the local approximation. 

To assess the sensitivity of the reduced model to these approximations, we construct variants in which the omitted interactions are progressively restored. Each variant is recalibrated using the same reference structures while keeping the underlying fitted SK-TB parameters fixed. In the combined sensitivity calculation, we retain one selected orbital channel per Bi and Ch site, direct Bi--Ch hopping, and the complete 12-orbital O subspace, including O--O hopping. Coupling through nearest-neighbor Bi--O and Ch--O bonds generates onsite, Bi--Ch, and intersite self-energy corrections. Other Bi and Ch orbital channels, direct Bi--Bi and Ch--Ch intersite hopping, SOC beyond the selected channel shifts, and self-consistency in the energy argument are not included. This calculation therefore assesses the sensitivity of the restricted-channel model to the omitted interactions rather than providing an exact downfolding of the full spinor SK-TB Hamiltonian. The magnitudes of the omitted interactions, prediction errors, recalibrated coefficients, and self-energy comparisons are documented in Supplementary Tables~S18--S22.

\subsection{Orbital-channel decomposition and SOC projection}

To construct channel-resolved effective Hamiltonians, we distinguish the axial \(\text{p}_z\) orbital channel from the in-plane \((\text{p}_x,\text{p}_y)\) subspace. Starting from the onsite SOC interaction \(H_{\mathrm{SOC}}^{(X)}=\lambda_X\mathbf L\cdot\mathbf S\) (Eq.~\ref{eq:hamiltonian_SOC}), we project the SOC operator onto these orbital subspaces. In the spinor basis, \(\{\text{p}_x\uparrow,\text{p}_y\uparrow,\text{p}_z\uparrow,p_x\downarrow,\text{p}_y\downarrow,\text{p}_z\downarrow\}\), the corresponding projectors are
\begin{align}
& P_z^{\mathrm{orb}}
= I_2 \otimes |\text{p}_z\rangle\langle \text{p}_z|, \\
& P_{xy}^{\mathrm{orb}} = I_2 \otimes \left(|\text{p}_x\rangle\langle \text{p}_x| + |\text{p}_y\rangle\langle \text{p}_y| \right), 
\end{align}
where \(I_2\) is the identity in spin space. Within the restricted orbital subspaces, the axial projection satisfies \(P_z^{\mathrm{orb}}H_{\mathrm{SOC}}P_z^{\mathrm{orb}}=0\), while the in-plane projection reduces to \(\lambda L_zS_z\), with eigenvalues \(\pm\lambda/2\), each forming a Kramers-degenerate pair. Thus, the axial channel has no direct SOC shift within this restricted projection, while the in-plane subspace contains two SOC-split branches. These projected energies differ from the full atomic SOC spectrum because interchannel SOC mixing is excluded.

We retain the positive-energy in-plane \((\text{p}_x,\text{p}_y)\) branch in the reduced band-edge model and define the channel-dependent reference energies as
\begin{equation}
\varepsilon_X^{(c)} = \varepsilon_X+s_c\lambda_X,
\qquad s_z=0,\quad s_{xy}=\frac12.
\label{eq:epsilon_channels}
\end{equation}
Here, \(X\in\{\mathrm{Bi,Ch}\}\), \(c=z\) denotes the axial \(p_z\) channel, and \(c=xy\) denotes the selected \(+\lambda_X/2\) in-plane branch, such that \(\varepsilon_X^{(xy)}\equiv\varepsilon_X^{(xy,+)}\). This projection provides a consistent set of effective reference energies for the subsequent Bi--O and Ch--O hybridization analysis. However, it remains an approximation because SOC-mediated mixing between the axial and in-plane orbital channels, which is retained in the full SK-TB Hamiltonian, is neglected in the reduced channel projection.

The full SK-TB model assigns a common bare onsite energy \(\varepsilon_X\equiv\varepsilon_p^X\) to the three \(p\) orbitals of each species, with orbital anisotropy arising from the hopping network, crystal symmetry, and SOC. The fitted model retains all three \(p\) orbitals, both spin components, the SK hopping network, and onsite SOC for Bi, Ch, and O. In the reduced model, the reference energies \(\varepsilon_X^{(c)}\) in Eq.~\ref{eq:epsilon_channels} are used directly to construct the Bi--O and Ch--O energy denominators, without applying any further SOC shifts. Oxygen is represented by its fitted SK-TB onsite energy \(\varepsilon_{\mathrm O}\) without an explicit SOC shift in these local approximations, although its SOC is retained in the full SK-TB model. Local hybridization in the reduced model is approximated
using selected real-orbital SK hopping amplitudes
(Eq.~\ref{eq:sk_hopping_matrix_element}),
rather than explicitly retaining all SOC-mixed orbital
hopping channels. These amplitudes enter the Bi--O
and Ch--O self-energy approximations in
Eqs.~\ref{eq:sigma_bi_channels} and
\ref{eq:star_graph}, respectively. The resulting equilibrium channel energies and self-energy corrections are reported in Table~\ref{tab:lowdin}.

\subsection{Perturbative Bi--O self-energy}

We evaluate the Bi--O contribution to the L\"owdin self-energy in Eq.~\ref{eq:lowdin_general} using a local second-order approximation. Each Bi site has four equivalent O neighbors, with the selected \(\text{p}_z-\text{p}_z\) hopping \(t_{zz}^{\mathrm{Bi-O}}(\mathbf r_{\mathrm{BiO}})\) obtained from the general SK hopping expression in Eq.~\ref{eq:sk_hopping_matrix_element}. The corresponding direction cosine along the crystallographic \(c\) axis is \(l_z=\Delta z_{\mathrm{BiO}}c/d_{\mathrm{Bi-O}}\), where \(\Delta z_{\mathrm{BiO}}\) is the fractional out-of-plane displacement including the appropriate periodic image, and \(d_{\mathrm{Bi-O}}\) is the bond length (see Fig.~\ref{fig:local_coordination}). The factors \(l_z^2\) and \(1-l_z^2\) determine the relative contributions of the \(\sigma\)- and \(\pi\)-type hopping integrals to the \(\text{p}_z\)--\(\text{p}_z\) matrix element, \(t_{zz}^{\mathrm{Bi-O}}(\mathbf r_{\mathrm{BiO}})\), along the tilted Bi--O bond. 

Using the channel-dependent reference energies \(\varepsilon_X^{(c)}\) (Eq.~\ref{eq:epsilon_channels}), the Bi--O energy separations are
\begin{equation}
  \Delta_\mathrm{BiO}^{(z)} = \varepsilon_\mathrm{Bi} - \varepsilon_O,
  \qquad
  \Delta_\mathrm{BiO}^{(xy)} = \left(\varepsilon_\mathrm{Bi}+\frac{\lambda_\mathrm{Bi}}{2}\right) - \varepsilon_O.
  \label{eq:delta_bio_channels}
\end{equation}
Approximating the O-subspace matrix inverse in Eq.~\ref{eq:lowdin_general} by the corresponding local energy denominator and retaining one \(p_z\)--\(p_z\) hopping contribution from each of the four O neighbors gives
\begin{align}
 & \Sigma_\mathrm{Bi}^{(c)} \simeq \frac{4 \left|t_{zz}^{\mathrm{Bi-O}} (\mathbf{r}_{\mathrm{BiO}}) \right|^2}{\Delta_\mathrm{BiO}^{(c)}},
  \qquad
  \text{Bi}_{\text{p}_c} = \varepsilon_\mathrm{Bi} + s_c\lambda_\mathrm{Bi} + \Sigma_\mathrm{Bi}^{(c)}, \nonumber \\ 
&  c\in\{z,xy\},\qquad s_z=0,\quad s_{xy}=\frac12.
  \label{eq:sigma_bi_channels}
\end{align}
Equation~\ref{eq:sigma_bi_channels} uses the same selected \(p_z\)--\(p_z\) hopping amplitude for both the axial and in-plane channels, with SOC entering through channel-dependent energy denominators and reference energies. This is a scalar approximation that neglects additional orbital-mixing and O--O hopping contributions, rather than an exact projection of the full spinor Hamiltonian. Table~\ref{tab:lowdin} reports the corresponding energy separations, self-energies, and renormalized Bi channel energies. For the fitted parameters, \(\Delta_\mathrm{BiO}^{(c)}>0\), so the second-order Bi--O correction is positive and raises the effective Bi channel energy. The resulting \(\mathrm{Bi}_{p_c}\) quantities are renormalized channel energies, rather than bare SK-TB onsite parameters.

\subsection{Nonperturbative Ch--O local hybridization}

Each Ch site has eight neighboring O atoms in the two adjacent O layers. To describe Ch--O hybridization without assuming weak coupling, we construct a restricted star-graph model \(K_{1,8}\), retaining the selected Ch channel and one \(\text{p}_z\) orbital on each of the eight neighboring O sites. Within this approximation, the O--O and cross-orbital hopping terms are neglected. As in the Bi--O approximation, the same selected \(\text{p}_z\)--\(\text{p}_z\) hopping amplitude is used for both the axial and in-plane channels, with their different SOC reference energies entering through the energy denominators. The eight equivalent O \(\text{p}_z\) orbitals couple to Ch through a single normalized symmetric combination, $|O_s\rangle = \tfrac{1}{\sqrt8}\sum_{i=1}^{8}\ket{\mathrm{O}_i,\mathrm{p}_z}$, with effective hopping \(\sqrt8 V_{\text{p}_z,\text{p}_z}^{\mathrm{Ch-O}}\). The remaining seven orthogonal O combinations decouple within the restricted star model, reducing its coupled sector to a \(2\times2\) Hamiltonian. Using the channel reference energy \(\varepsilon_{\mathrm{Ch}}^{(c)}\) from Eq.~\ref{eq:epsilon_channels}, with \(\Delta_{\mathrm{ChO}}^{(c)}=\varepsilon_{\mathrm{Ch}}^{(c)}-\varepsilon_{\mathrm O}\), the restricted Hamiltonian becomes
\begin{equation}
  H_\mathrm{star}^{(c)} = \begin{pmatrix} \varepsilon_\mathrm{Ch}+s_c\lambda_\mathrm{Ch} & \sqrt8\,V \\ \sqrt8\,V^{*} & \varepsilon_O \end{pmatrix}, \quad V=V_{\text{p}_z,\text{p}_z}^\mathrm{Ch-O} .
\label{eq:ch_star_hamiltonian}
\end{equation}
Diagonalizing this Hamiltonian gives
\begin{equation}
E^{(c)}_{\pm} = \frac{\varepsilon_{\mathrm{Ch}}^{(c)}+\varepsilon_{\mathrm O}}{2}
\pm
\sqrt{
\left(\frac{\Delta_{\mathrm{ChO}}^{(c)}}{2}\right)^2
+8|V_{\text{p}_z,\text{p}_z}^{\mathrm{Ch-O}}|^2
}.
\end{equation}
For all three compounds, \(\Delta_{\mathrm{ChO}}^{(c)}>0\) (Table~\ref{tab:lowdin});  the upper and lower eigenvalues approach the uncoupled Ch and O reference energies, respectively, as \(V_{\text{p}_z,\text{p}_z}^{\mathrm{Ch-O}}\to0\). We therefore define the corresponding Ch energy correction as
\begin{align}
\Sigma_{\mathrm{Ch}}^{(c)} &=E_+^{(c)}-\varepsilon_{\mathrm{Ch}}^{(c)} \nonumber \\
&=-\frac{\Delta_{\mathrm{ChO}}^{(c)}}{2} +\sqrt{
\left(\frac{\Delta_{\mathrm{ChO}}^{(c)}}{2}\right)^2
+8|V_{\text{p}_z,\text{p}_z}^{\mathrm{Ch-O}}|^2
}.
\label{eq:star_graph}
\end{align}
Adding these local self-energy corrections to the channel reference energies, together with the selected direct Ch--Ch contribution to the in-plane channel, gives the renormalized Ch energies:
\begin{align}
  \text{Ch}_{\text{p}_z} &= \varepsilon_\mathrm{Ch} + \Sigma_\mathrm{Ch}^{(z)}, \nonumber \\
  \text{Ch}_{\text{p}_{xy}} &= \varepsilon_\mathrm{Ch} + \frac{\lambda_\mathrm{Ch}}{2} + \Sigma_\mathrm{Ch}^{(xy)} + 2V_{\text{pp}\sigma}^\text{Ch-Ch}.
  \label{eq:ch_channels}
\end{align}
As in Eq.~\ref{eq:sigma_bi_channels}, both orbital channels use the same selected \(\text{p}_z-\text{p}_z\) hopping amplitude. The term \(2V_{pp\sigma}^{\mathrm{Ch-Ch}}\) represents a selected direct in-plane Ch--Ch hopping contribution. It is included in the effective in-plane Ch channel energy, separately from the Ch--O self-energy, and does not represent the complete Ch--Ch Bloch hopping contribution. In the weak-coupling limit, Eq.~\ref{eq:star_graph} approaches \(\Sigma_{\mathrm{Ch}}^{(c)}\approx8|V_{\text{p}_z,\text{p}_z}^{\mathrm{Ch-O}}|^2/\Delta_{\mathrm{ChO}}^{(c)}\), analogous to the second-order Bi--O correction in Eq.~\ref{eq:sigma_bi_channels}. From the fitted parameters in Table~\ref{tab:lowdin}, the ratios of collective coupling-to-energy-separation are approximately 0.16--0.20 for Bi--O and 0.35--0.59 for Ch--O, where the respective collective couplings are \(2|t_{zz}^{\mathrm{Bi-O}}|\) and \(\sqrt8|V_{\text{p}_z,\text{p}_z}^{\mathrm{Ch-O}}|\). The Ch--O coupling ratios are consistently larger than the corresponding Bi--O ratios, supporting the use of the nonperturbative expression within the restricted star model. These ratios characterize only the selected p$_z$--p$_z$ coupling and do not account for cross-orbital hopping contributions, whose effects are examined in Supplementary Table~S22.

\begin{table}[tp]
\caption{{\bf Channel-resolved energy separations, O-mediated self-energy corrections, and effective Bi and Ch orbital-channel energies at equilibrium (eV).} The axial ($z$) and selected in-plane ($xy$) channels use the reference energies defined in Eq.~\ref{eq:epsilon_channels}. Bi--O and Ch--O corrections are evaluated using Eqs.~\ref{eq:sigma_bi_channels} and \ref{eq:star_graph}, respectively. The effective in-plane Ch energy additionally includes the selected direct Ch--Ch hopping contribution in Eq.~\ref{eq:ch_channels}.}
\label{tab:lowdin}

\begin{ruledtabular}

\begin{tabular}{lcccc}
 & \multicolumn{2}{c}{$z$ channel} &
   \multicolumn{2}{c}{$xy$ channel} \\
 & $\Delta_{\mathrm{BiO}}^{(z)}$
 & $\Sigma_{\mathrm{Bi}}^{(z)}$
 & $\Delta_{\mathrm{BiO}}^{(xy)}$
 & $\Sigma_{\mathrm{Bi}}^{(xy)}$ \\
\hline
$\Bis$  & 5.329 & 0.207 & 5.957 & 0.185 \\
$\Bise$ & 4.923 & 0.198 & 5.501 & 0.177 \\
$\Bite$ & 4.369 & 0.149 & 5.003 & 0.130 \\
\end{tabular}

\vspace{4pt}

\begin{tabular}{lcccc}
 & \multicolumn{2}{c}{$z$ channel} &
   \multicolumn{2}{c}{$xy$ channel} \\
 & $\Delta_{\mathrm{ChO}}^{(z)}$
 & $\Sigma_{\mathrm{Ch}}^{(z)}$
 & $\Delta_{\mathrm{ChO}}^{(xy)}$
 & $\Sigma_{\mathrm{Ch}}^{(xy)}$ \\
\hline
$\Bis$  & 0.978 & 0.267 & 1.035 & 0.257 \\
$\Bise$ & 0.568 & 0.092 & 0.727 & 0.076 \\
$\Bite$ & 1.470 & 0.199 & 1.581 & 0.188 \\
\end{tabular}

\vspace{4pt}

\begin{tabular}{lcccc}
 & $\mathrm{Bi}_{\text{p}_z}$ & $\mathrm{Ch}_{\text{p}_z}$
 & $\mathrm{Bi}_{\text{p}_y}$ & $\mathrm{Ch}_{\text{p}_y}$ \\
\hline
$\Bis$  & -2.014 & -6.305 & -1.407 & -6.021 \\
$\Bise$ & -1.275 & -5.736 & -0.719 & -4.725 \\
$\Bite$ & 0.126 & -2.722 & 0.741 & -1.361 \\
\end{tabular}
\end{ruledtabular}
\end{table}

\subsection{Effective Bi--Ch two-level Hamiltonian}

Using the renormalized Bi and Ch channel energies from Eqs.~\ref{eq:sigma_bi_channels} and \ref{eq:ch_channels}, respectively, as reported in Table~\ref{tab:lowdin}, we construct an approximate two-level Bi--Ch Hamiltonian for each selected channel \(c\in\{z,xy\}\). The average and half-difference of these energies are defined as
\begin{equation}
\bar e_c
=\frac{\mathrm{Bi}_{\text{p}_c}+\mathrm{Ch}_{\text{p}_c}}{2},
\qquad
\delta e_c
=\frac{\mathrm{Bi}_{\text{p}_c}-\mathrm{Ch}_{\text{p}_c}}{2}. 
\label{eq:channel_center_detuning}
\end{equation}
Here, \(\bar e_c\) represents the center of the two-level spectrum, while \(\delta e_c\) is the effective Bi–Ch energy half-detuning that governs orbital hybridization together with the hopping \(|\mathbb S_c(\mathbf{k})|\). Within the two-level model, the degree of Bi--Ch orbital mixing depends on the ratio \(|\mathbb S_c(\mathbf{k})|/(2|\delta e_c|)\), with stronger mixing when the hopping becomes comparable to the onsite-energy separation. We denote the channel centers and half-detunings by \((\bar e_z,\delta e_z)\) and \((\bar e_{xy},\delta e_{xy})\) for the axial and in-plane channels, respectively. For the in-plane channel, we use \(\text{p}_y\) as the representative label associated with \(X=(\pi/a,0,0)\); the corresponding \(p_x\) channel at the symmetry-equivalent \(Y\) point is related by tetragonal symmetry. This notation represents a selected scalar orbital channel rather than a pure \(\text{p}_y\) SOC eigenstate.

The resulting channel-dependent effective Hamiltonian is
\begin{equation}
  H^{(c)}_{2\times2}(\mathbf{k}) =
\begin{pmatrix}
\bar e_c+\delta e_c
& \mathbb S_c(\mathbf{k})\\
\mathbb S_c^*(\mathbf{k}) & \bar e_c-\delta e_c
\end{pmatrix},
\label{eq:two_level_hamiltonian}
\end{equation}
where \(\mathbb S_c(\mathbf{k})\) is the momentum-dependent Bi–Ch hopping structure factor. Diagonalizing this Hamiltonian gives
\begin{equation}
E^{(c)}_\pm(\mathbf{k}) = \bar e_c
\pm
\sqrt{
\delta e_c^2+
|\mathbb S_c(\mathbf{k})|^2
}.
\label{eq:two_level_eigenvalues}
\end{equation}
Because the effective Bi energies exceed the corresponding Ch energies (Table~\ref{tab:lowdin}), the upper (\(E_+\)) and lower (\(E_-\)) branches are predominantly Bi- and Ch-derived, respectively, when the hopping is small relative to the effective onsite-energy separation. These branches can be described as antibonding-like and bonding-like combinations, respectively, within the two-level model. The resulting analytical eigenvalues serve as effective band-edge descriptors, rather than exact eigenvalues of the full spinor SK-TB Hamiltonian.

\subsection{Structure factors at high-symmetry points} \label{subsec:struct_factors_methods}

We construct momentum-dependent Bi--Ch coupling descriptors using the local bond geometry (Fig.~\ref{fig:local_coordination}), the distance-dependent SK hopping integrals (Eq.~\ref{eq:sk_hopping_matrix_element}), and the Bloch-phase-weighted hopping sums. The four tilted Bi--Ch bonds have length $d_{\mathrm{Bi-Ch}}=\sqrt{a^2/2+L_1^2}$, while $L_3$ denotes the axial Bi--Ch separation. We consider the axial $p_z$ channel at $\Gamma$ and $M$ and the selected in-plane $p_y$ channel at $X$. The underlying Bloch hopping sum is defined in Eq.~\ref{eq:general_structure_factor}, with the detailed bond-phase analysis provided in the Supplementary Information.

For the axial channel, the coupling is evaluated between the Ch orbital and the normalized even combination of the two symmetry-related Bi sublattice orbitals, $(|\mathrm{Bi}_1\rangle+|\mathrm{Bi}_2\rangle)/\sqrt{2}$. This normalization introduces a factor of $\sqrt{2}$ relative to the hopping sum for an individual Bi site. At $\Gamma$, the four tilted Bi--Ch bonds and the axial bond contribute to the selected coupling, whereas at $M$ the tilted-bond p$_z$--p$_z$ contributions cancel through their Bloch phases, leaving the axial hopping term. The resulting normalized structure factors are given in Eqs.~\ref{eq:ssig_gamma} and \ref{eq:ssig_m}, respectively.

At $X=(\pi/a,0,0)$, the tilted-bond diagonal p$_y$--p$_y$ contributions also cancel in the selected Bloch sum. To retain sensitivity to in-plane Bi--Ch hybridization, we construct the effective descriptor $\mathbb{S}_{\mathrm{eff}}^X$ from the magnitudes of selected $pp\pi$ hopping integrals evaluated at the tilted and axial bond lengths (Eq.~\ref{eq:spi}). The nonzero tilted-bond contribution and absolute-value combination are phenomenological modeling choices, rather than an exact projection of the full spinor SK-TB Hamiltonian. The resulting $\Gamma$-, $M$-, and $X$-point couplings are used in the two-level band-edge descriptors defined below.

\subsection{Analytical band-edge descriptors}
\label{subsec:tb_eigenvalues}

We construct three analytical band-edge descriptors for the $\Bich$ (Ch = S, Se, Te) family from the eigenvalues of the effective two-level Hamiltonian in Eq.~\ref{eq:two_level_hamiltonian}, using the compound-specific renormalized Bi and Ch channel energies and the high-symmetry-point coupling descriptors defined above. For the axial channel, we retain the upper eigenvalue branch at $\Gamma$ and $M$, whereas for the selected in-plane channel at $X$, we retain the lower branch. The same analytical expressions are used for all three compounds, with their material dependence entering through the fitted SK-TB parameters and structural geometry. The resulting descriptors are
\begin{align}
  \EG &= \bar{e}_{z} + \sqrt{\dz^2 + |\mathbb{S}^\Gamma|^2},
  \label{eq:EG}\\
  \EM &= \bar{e}_{z} + \sqrt{\dz^2 + |\mathbb{S}^M|^2},
  \label{eq:EM}\\
  \EX &= \bar{e}_{xy} - \sqrt{\dy^2 +
         |\mathbb{S}_\mathrm{eff}^X|^2}.
  \label{eq:EX}
\end{align}
Here, $(\bar{e}_{z},\dz)$ and $(\bar{e}_{xy},\dy)$ denote the center and
half-difference of the renormalized Bi and Ch channel
energies for the axial and selected in-plane channels,
respectively. The coupling descriptors
$\mathbb{S}^\Gamma$, $\mathbb{S}^M$, and
$\mathbb{S}_\mathrm{eff}^X$ are defined in
Eqs.~\ref{eq:ssig_gamma}, \ref{eq:ssig_m},
and \ref{eq:spi}.
The upper axial-channel branches provide conduction-related descriptors, while the lower in-plane branch provides a valence-related descriptor, motivated by the orbital projections in Fig.~\ref{fig:band_dos_structures}. The descriptors combine the O-renormalized channel energies (Eqs.~\ref{eq:sigma_bi_channels} and \ref{eq:star_graph}) with geometry-dependent Bi--Ch hopping. In particular, \(E_M\) characterizes the selected axial-channel response and is not identified with the lowest DFT conduction state at \(M\). The three descriptors serve as inputs to the calibrated CBM and VBM expressions described below.

\subsection{Band-edge calibration and gap prediction}
\label{subsec:bandedge_calibration}

The analytical descriptors $\EG$, $\EM$, and $\EX$ (Eqs.~\ref{eq:EG}--\ref{eq:EX}) capture selected orbital-interaction and structural contributions to the electronic band edges but do not directly reproduce their DFT band-edge energies. We therefore construct compound-specific polynomial expressions for the CBM and VBM using the functional forms presented in Eqs.~\ref{eq:cbm_formula} and \ref{eq:vbm_formula}, respectively, and obtain the predicted band gap from Eq.~\ref{eq:predicted_bandgap}. The CBM expression combines the axial descriptors $E_\Gamma$ and $E_M$, including quadratic and mixed terms describing their deviations from equilibrium. The VBM expression combines the in-plane descriptor $E_X$ with the effective in-plane orbital-energy center $\bar e_{xy}$. These polynomial terms are empirically calibrated rather than independently derived microscopic interaction parameters. The functional forms are shared across the family, but each compound has its own coefficients. For each compound, the equilibrium CBM and VBM energies fix the intercepts \(n_5\) and \(m_4\) so that the reference equilibrium band edges are reproduced by construction. The remaining coefficients (\(n_1\)--\(n_4\) and \(m_1\)--\(m_3)\) are obtained by unweighted ordinary least squares without regularization using the six non-equilibrium calibration structures. The final coefficients and equilibrium descriptor references are reported in Tables~\ref{tab:cbm_coeffs} and \ref{tab:vbm_coeffs}. Predictions for other structures use these coefficients without refitting.
\begin{table} [tp]
\caption{\textbf{Compound-specific CBM calibration
coefficients.} Parameters of Eq.~\ref{eq:cbm_formula} fitted using seven structures per compound. The coefficients $n_3$ and $n_4$ have units of eV$^{-1}$; $n_5$, $\EG^0$, and $\EM^0$ are in eV. The remaining coefficients are dimensionless.}
\label{tab:cbm_coeffs}
\small
\setlength{\tabcolsep}{3pt}
\resizebox{\columnwidth}{!}{%
\begin{tabular}{lccccccc}\hline\hline
\rule{0pt}{2.8ex}%
 & $n_1$ & $n_2$ & $n_3$ & $n_4$ & $n_5$ & $\EG^0$ & $\EM^0$ \rule[-1.2ex]{0pt}{0pt} \\
\hline
\rule{0pt}{2.6ex}%
$\Bis$  & -0.88 & -2.61 & -108.29 & +211.79 & -5.17 & -1.69 & -1.99 \\
$\Bise$ & -3.99 & -4.83 & +10.89 & -47.52 & -10.45 & -1.25 & -1.27 \\
$\Bite$ & +0.73 & +0.19 & -9.02 & -2.55 & -0.38 & +1.92 & +0.16 \rule[-1.2ex]{0pt}{0pt} \\\hline\hline
\end{tabular}}
\end{table}

\begin{table} [tp]
\caption{\textbf{Compound-specific VBM calibration
coefficients.} Parameters of Eq.~\ref{eq:vbm_formula}
fitted using seven structures per compound. The coefficient $m_2$ has units of eV$^{-1}$;
$m_4$ and $E_X^0$ are in eV.
The remaining coefficients are dimensionless.}
\label{tab:vbm_coeffs}
\begin{ruledtabular}
\begin{tabular}{lccccc}
  & \multicolumn{1}{c}{$m_1$} & \multicolumn{1}{c}{$m_2$}
  & \multicolumn{1}{c}{$m_3$} & \multicolumn{1}{c}{$m_4$ (eV)}
  & \multicolumn{1}{c}{$E_{X}^{0}$ (eV)} \\
\hline
$\Bis$  & +0.216 & +87.930 & +1.606 & +7.059 & -6.350 \\
$\Bise$ & +0.280 & -1.034 & -1.409 & -2.544 & -5.387 \\
$\Bite$ & +3.043 & +10.558 & -6.884 & +2.084 & -1.420 \\
\end{tabular}
\end{ruledtabular}
\end{table}

\subsection{Training and validation protocol}
\label{subsec:calibration_validation}

Each compound has seven structures for band-edge calibration: the equilibrium geometry, biaxial strains \(\varepsilon_{ab}=\pm1\%\) and \(\pm3\%\), and \(c\)-axis strains \(\varepsilon_c=\pm2\%\). Four additional structures per compound, biaxial \(\varepsilon_{ab}=\pm2\%\) and \(c\)-axis \(\varepsilon_c=\pm1\%\), are excluded from this calibration and used for evaluation. For each structure, the fitted SK-TB hopping functions are evaluated on the relaxed geometry, and Eqs.~\ref{eq:EG}--\ref{eq:EX} generate the descriptor inputs to the fixed calibration functions. The CBM and VBM reference energies are taken relative to the Fermi energy of each structure's mBJ+SOC DFT calculation; their difference provides the signed band-edge separation. We evaluate the held-out absolute CBM, VBM, and gap errors and summarize the corresponding mean and maximum errors in Table~\ref{tab:accuracy}. The four evaluation structures were held out from the band-edge calibration, but not from the earlier Stage-2 SK-TB fit, which included the \(\pm1\%\) and \(\pm2\%\) strain structures. Consequently, the evaluation assesses within-compound interpolation of the calibrated band-edge functions conditional on the previously fitted SK-TB model; it is not an independent test of transferring the entire multistage framework to previously unseen DFT configurations or compounds.

\section*{Data availability}
All data supporting the findings of this study are provided in the main text and Supplementary Information. 

\section*{Code availability}
The computational codes and scripts used in this study are available from the corresponding author upon reasonable request.

\bibliography{band-edge}
\bibliographystyle{naturemag}

\section*{Acknowledgments}

This work utilized the Alpine high performance computing resource at the University of Colorado Boulder. Alpine is jointly funded by the University of Colorado Boulder, the University of Colorado Anschutz, Colorado State University, and the National Science Foundation (award 2201538).

\section*{Funding}

This work was partially supported by the Defense Advanced Research Projects Agency, Defense Sciences Office (Agreement No. HR0011-16-2-0043); the Defense Advanced Research Projects Agency (Agreement No. HR00112390125); the National Science Foundation Harnessing the Data Revolution program (Award No. OAC 1940153); and the Colorado Office of Economic Development and International Trade (OEDIT), through the Advanced Industries Proof of Concept Grant (Award No. CTGG1 2026-2089). The funders had no role in study design, data analysis and interpretation, manuscript preparation, or the decision to submit the work for publication.

\section*{Author contributions}

S.P. performed the DFT calculations, developed the SK-TB model, conducted the analytical and numerical calculations, and prepared the initial manuscript draft. S.N. conceived the project, guided the development of the theoretical framework, directed the analysis and interpretation, supervised the research, and reorganized and revised the manuscript into its final form. All authors reviewed the manuscript.

\section*{Competing interests}

The authors declare no competing interests.

\end{document}